\def\KCSFullVersion{1}
\makeatletter
\AddToHook{package/thm-restate/after}{%
  \@ifundefined{newcounteralias}{}{%
    \renewcommand\thmt@autorefsetup{%
      \@xa\def\csname\thmt@envname autorefname\@xa\endcsname\@xa{\thmt@thmname}%
    }%
  }%
}
\makeatother
\documentclass[a4paper,USenglish,thm-restate]{lipics-v2021}
\hideLIPIcs %

\usepackage{tikz}
\usetikzlibrary{arrows.meta,shapes.geometric}

\usepackage{microtype}
\usepackage{arydshln}
\usepackage{xspace}

\usepackage[linesnumbered,ruled,vlined,noend]{algorithm2e}
\SetKwInput{KwParams}{Parameters}
\SetKwInput{KwConstants}{Constants}
\SetKw{And}{and}
\DontPrintSemicolon

\theoremstyle{plain}

\theoremstyle{definition}

\def\E{\mathcal{E}}

\def\M{\mathcal{M}}

\newcommand{\budgetSort}{\textsc{PolychromaticSort}\xspace}
\newcommand{\equiSort}{\textsc{EquiSort}\xspace}
\newcommand{\mergeColors}{\textsc{MergeColors}\xspace}
\newcommand{\splitbucket}{\textsc{SplitBucket}\xspace}

\title{An \texorpdfstring{$O(k \log n)$}{O(k log n)} competitive algorithm for \texorpdfstring{$k$}{k}-chromatic generalized sorting with priced information}
\titlerunning{\texorpdfstring{$k$}{k}-chromatic sorting with priced information}
\author{Mayank Goswami}{Queens College, City University of New York, Flushing, NY, USA}{mayank.goswami@qc.cuny.edu}{}{Supported by NSF grant CCF-2503086.}
\author{Riko Jacob}{IT University of Copenhagen, Copenhagen, Denmark}{rikj@itu.dk}{}{}
\authorrunning{M. Goswami and R. Jacob}
\Copyright{Mayank Goswami and Riko Jacob}
\ccsdesc[500]{Theory of computation~Sorting and searching}
\keywords{Sorting, priced information, competitive analysis, randomized algorithms}

\ifdefined\KCSFullVersion
  \newcommand{\versiontext}[2]{#1}
\else
  \newcommand{\versiontext}[2]{#2}
\fi
\providecommand{\EquiSortStatement}[1]{%
  \ifcsname EquiSortRestate#1\endcsname
    \csname EquiSortRestate#1\endcsname*%
  \else
    \csname EquiSortDeclare#1\endcsname
  \fi
}

\begin{document}
\nolinenumbers
\maketitle
\begin{abstract}
    We study the problem of sorting with priced information in the $k$-chromatic setting. The input is a collection $V$ of $k$ sets $V_1,\cdots,V_k$ of total size $\vert V \vert = n$ and a $k \times k$ symmetric nonnegative matrix $C$ with possibly $\infty$ entries. $C(i,j)$ is the cost to compare a key in $V_i$ to a key in $V_j$, and the goal is to sort $V$ with minimum cost. The performance of an algorithm is measured by its \emph{competitive ratio}, which is the worst case (over all possible instances) ratio of its cost on that instance to the cost of the neighboring comparisons in the sorted order of that instance.

    We present a randomized algorithm with an $O(k \log n)$ competitive ratio. This resolves an open question in the original work on this problem (Charikar, Fagin, Guruswami, Kleinberg, Raghavan, and Sahai, STOC 2000), where it was asked for $k=2$. Our result also rules out the family of $O(1)$-chromatic instances as a candidate for an $\omega(\log n)$ lower bound instance, a major open problem in this area. Furthermore, for the arbitrary (i.e., $k=n$) setting with up to ${n \choose 2}$ different costs, (Gupta and Kumar, FOCS 2001) gave an $O(n)$ competitive algorithm, and (Jiang, Wang, Zhang and Zhang, ICALP 2024) provided an algorithm with $o(n)$ competitive ratio if the number of different costs is $o(\log n)$. Our result identifies an interesting class of instances that allow an algorithm with $\tilde{O}(n^{1-\frac{\epsilon}{2}})$ competitive ratio despite having $\widetilde{\Omega}(n^{2-\epsilon})$ many different costs.
\end{abstract}

\section{Introduction}\label{sec:intro}

A natural generalization of the classical comparison-based sorting problem is the problem of \emph{sorting with priced information}, where different comparisons have different costs, and the goal is to sort with cheapest cost.
Formally, the input is a non-negatively weighted complete graph $G$ on $n$ vertices (called elements), with the weights $c(i,j) \in \mathbb{R}_{\geq 0} \cup \infty$ denoting the cost\footnote{A cost of infinity on an edge means the two elements cannot be compared, and such elements should not be consecutive in the sorted order.} to compare elements $v_i$ and $v_j$.
A total order $\pi:[n] \rightarrow [n]$ on the elements is promised, with $v_{\pi(1)} < v_{\pi(2)} \cdots < v_{\pi(n)}$.
An algorithm for this problem has to discover $\pi$ by querying edges in $G$ and paying the associated costs.
The \emph{competitive ratio} of an algorithm is simply its cost divided by $\sum_{i=1}^{n-1} c(\pi(i),\pi(i+1))$.
This problem was introduced as an open problem by Charikar, Fagin, Guruswami, Kleinberg, Raghavan and Sahai in STOC 2000~\cite{charikar2002query}.
In FOCS '01 Gupta and Kumar~\cite{gupta2001sorting} gave an algorithm with $O(n)$ competitive ratio for arbitrary costs.
The question on whether there is an algorithm with $o(n)$ competitive ratio for arbitrary costs is still open.
The existing belief in the community is that such an algorithm is unlikely, and that the situation for arbitrary costs is bleak~\cite{gupta2001sorting,6108244,kuszmaulnarayanan}.
However, on the lower bound side, the only known lower bound is just $\Omega(\log n)$ from classical unit-cost sorting: all costs are one, so $\sum_{i=1}^{n-1} c(\pi(i)\pi(i+1))=n-1$, and any algorithm must have $\Omega(n \log n)$ cost.\footnote{All logarithms in this paper are binary.}
Thus, there is an \emph{exponential gap} in the upper and lower bounds.

In fact, Charikar et al.\cite{charikar2002query} left open the simple \emph{bichromatic sorting} case when the costs arise from a bichromatic graph; i.e., the vertices are partitioned into two sets $A$ and $B$, and there are three costs for the three types of comparisons. In ITCS'24 Goswami and Jacob~\cite{goswami2024algorithm} gave an algorithm with a $O(\log^3 n)$ competitive ratio for bichromatic sorting. This naturally motivates the question: is there a $\Theta(\log n)$ competitive algorithm for bichromatic sorting?

This paper studies a generalization of the bichromatic case called \emph{$k$-chromatic sorting}. Here the vertices are given one of $k < n$ colors, and the cost of a comparison depends only on the colors of the pair being compared, such that there are at most ${k \choose 2}+k $ different costs, consisting of ${k \choose 2}$ bichromatic costs, and $k$ monochromatic costs.

Apart from being a natural generalization of the original question by Charikar et al. \cite{charikar2002query}, $k$~chromatic sorting is interesting because of other important reasons: it is a well-motivated instance where our current techniques fall short, indicating it may be the lower bound instance that decreases/closes the aforementioned exponential gap between currently known upper and lower bounds. We expand on these aspects of $k$~chromatic sorting next.

A natural motivation for $k$-chromatic sorting is the situation where the data to be sorted is distributed across $k$ databases. This data is to be ranked by a proxy in some order, and the cost of an operation by the proxy depends on the pair of databases where the two keys come from. In this vein, Gupta and Kumar~\cite{gupta2001sorting} studied the \emph{structured cost setting} when every key has a \emph{type}, and the cost to compare two keys is a \emph{monotonic} function of their types. In contrast, in $k$-chromatic sorting there is no structure on the costs, and $k$ is typically much smaller than $n$. What sort of competitive ratio can one expect? \emph{Does the $O(\log^{3} n)$ result for bichromatic sorting by Goswami and Jacob~\cite{goswami2024algorithm} scale with increasing $k$ as $(\log n)^{O(k)}$, or $\text{poly}(k,\log n)$, or something else?}

\vspace{2mm}\noindent\textbf{$k$~chromatic sorting as a potential lower bound} For arbitrary costs, apart from the $O(n)$ competitive algorithm by Gupta and Kumar~\cite{gupta2001sorting}, the only other result was presented in ICALP'24 by Jiang, Wang, Zhang and Zhang \cite{jiang2024algorithms}. They showed that if $W$ is the \emph{number of distinct costs}, then there exists an algorithm with a competitive ratio of $\tilde{O}(n^{1-1/2W})$. This gives a $n^{1-\Omega(1)}$ ratio for all $W=O(1)$, but becomes $\Omega(n)$ when $W=\Omega(\log n)$. For $k$-chromatic sorting, $W$ is roughly $k^2/2$, and the competitive ratio of this algorithm is roughly $n^{(1-\frac{1}{k^2})}$. This competitive ratio is $\Omega(n)$ when $k \in \Omega(\sqrt{\log n})$.

 Recall that the only lower bound known, even on arbitrary costs, is $\Omega(\log n)$. In the quest for any $\omega(\log n)$ lower bound on the general version of the problem, one observes that existing results rule out random constructions, whether the graph edges are selected randomly \cite{6108244,kuszmaulnarayanan}, or whether the costs are random \cite{angelov2008sorting}. This indicates that a lower bound instance (if it exists) should have some structure. Could $k$-chromatic instances, for some $k=o(n)$, be the elusive lower bound?

If the non-infinite costs are all $\text{poly}(n)$ bounded, standard bucketing can reduce the number of costs $W$ to $O(\log n)$ while blowing up the competitive ratio by a factor of at most 2. Therefore, to construct a lower bound, it is enough to study structured inputs that have $O(\log n)$ colors on edges. A $k$-chromatic instance with $k=O(\sqrt{\log n})$ has exactly these many different costs, and it is precisely this value of $W$ where the latest result by Jiang, Wang, Wang, Zhang and Zhang~\cite{jiang2024algorithms} fails to remain sublinear! Again, $k$~chromatic setting appears as a natural barrier.

In this paper we show the following result.
\begin{restatable}{theorem}{maintheorem}
\label{thm:main}
 There exists a randomized algorithm \budgetSort that has a competitive ratio of $O(k \log n)$ in expectation and with probability at least $1-\frac{1}{n}$ on any instance of $k$-chromatic sorting.
\end{restatable}

\noindent \textit{Remark 1.} We state both guarantees because contrary to what is standard in randomized algorithms, a whp bound for our problem does not necessarily imply a bound in expectation, since costs are allowed to be arbitrarily large (even $\infty$).

\noindent \textit{Remark 2.} While our main focus is on the cost analysis of \budgetSort, the algorithm can be implemented in $O(kn^2+k^3n\log n)$ time, counting comparisons and arithmetic operations at unit cost.
\versiontext{Appendix~\ref{sec:runtime} proves this bound.}{The full version gives the runtime analysis.}

\vspace{2mm}\noindent\textbf{Implications of Theorem~\ref{thm:main}}.

\vspace{3mm}\noindent\textbf{1.} For $k=O(1)$ our result resolves the original question posed by Charikar et al. \cite{charikar2002query}, where it was asked for $k=2$, giving the correct $\Theta(\log n)$ bound. For $k>2$, it dramatically improves upon the implied $n^{O\left(1-\frac{1}{k^2}\right)}$ competitive ratio by Jiang et al.\cite{jiang2024algorithms}: the existing competitive ratio is $\Omega(n)$ for $k=\Omega\left(\sqrt{\log n}\right)$, whereas the competitive ratio of  \budgetSort stays sublinear up to $k=o(n/\log n)$.

\vspace{1mm}\noindent\textbf{2.} The main result in Gupta and Kumar \cite{gupta2001sorting} shows that if the cost to compare two elements $v_i$ and $v_j$ is a \emph{monotonic} function of the two element ``types'', then one can obtain very good competitive ratios. In contrast, $k$-chromatic sorting makes no assumption on the costs, but it places a limit on the number of types. Thus, another way to interpret our result is that if the number of types $k$ is small, then it does not matter if the cost structure is monotonic or not, and one can obtain $O(k \log n)$ competitive ratio.

\vspace{1mm}\noindent\textbf{3.} Our result rules out $\Omega(n)$ lower bounds from the structured family of $k$-chromatic graphs. We remark that Gupta and Kumar \cite{gupta2001sorting} provided an instance with a $\Omega(n)$ lower bound on finding the \emph{maximum} using priced comparisons. This instance is a $3$-chromatic graph, so our result rules out an extension of this lower bound to sorting, even with $O(1)$ more colors.

\vspace{1mm}\noindent\textbf{4.} Consider the arbitrary costs problem: if by bucketing the costs (say by increasing them by a $O(1)$ factor) we get a graph with fewer costs such that the new graph can be $k$-colored in the above sense, then our algorithm obtains a competitive ratio of $O(k \log n)$.

\vspace{1mm}
\noindent\textbf{5.} The special case when $c_{ij} \in \{1,\infty\}$ is called \emph{generalized sorting}, or sorting with forbidden comparisons. In FOCS '11 Huang, Kannan and Khanna \cite{6108244} gave an algorithm for generalized sorting with a competitive ratio of $O(\sqrt{n} \log n)$. Again, no $\omega(\log n)$ lower bounds are known, so there is a big gap even for this special case. Our result shows that if the vertices of the graph can be $k$-colored such that the cost between any pair of colors is either $1$ or $\infty$, then in fact one can achieve a competitive ratio of $O(k \log n)$, which could be much smaller than $O(\sqrt{n} \log n)$. This special case was studied in a recent arxiv preprint by Manas~\cite{manas2025sorting}, who gives a $O(k + \log n)$ competitive algorithm.

\vspace{3mm}\noindent\textbf{Organization:} Section~\ref{sec:challenges} begins with the problem definition, and describes the obstacles faced by previous approaches. Section~\ref{sec:overview} presents \budgetSort. \versiontext{Appendix~\ref{sec:analysis} gives the complete analysis.}{The full version on arXiv contains the omitted proofs.}

\section{Problem Statement and Challenges}\label{sec:challenges}

\noindent\textbf{Problem Statement.} The input is a set $V=V_1 \sqcup \cdots \sqcup V_k$ where $|V|=n$, and a $k \times k$ symmetric cost matrix $C$.
We think of keys in $V_j$ as having color $j$, and for $x,y \in V$, write $c(x,y)=c(\mathrm{color}(x),\mathrm{color}(y))$.
An (adaptive) algorithm has to sort $V$, and pay $c(x,y)$ when it compares keys $x$ and $y$, with this cost only depending on the colors of $x$ and $y$.
We assume that all keys are distinct.

We compare the algorithm's cost to the verification cost along the true order. We denote the lower bound of having to compare neighboring elements in the final order as the cost of the Hamiltonian. Let $\pi$ denote the (unknown) true total order on the $n$ elements.

\EquiSortStatement{HamiltonianMeasure}

We assume that every Hamiltonian edge has finite cost; otherwise sorting is impossible. The Hamiltonian measure is a lower bound on the cost of any algorithm for that instance. We interpret an $R$-competitive guarantee as a cost bound of $R\nu(\pi)$, including when $\nu(\pi)=0$. In that case, free preprocessing already determines the total order.

\subsection{Current techniques fall short}\label{sec:greedyfails}

Our approach differs significantly from known approaches, specifically the $O(n)$ competitive algorithm by Gupta and Kumar \cite{gupta2001sorting} and the $O(n^{(1-\frac{1}{2W})})$ (here $W$ is the number of distinct costs) competitive algorithm by Jiang, Wang, Zhang and Zhang \cite{jiang2024algorithms}. Both previous algorithms are ``greedy'' in that they sort the costs and try to extract $G_{\leq c}$, the partial order implied by all comparisons of cost at most $c$, before resorting to comparisons with cost larger than $c$.

However, the following example shows that insisting on finding $G_{\leq c}$ while forbidding comparisons of cost larger than $c$ is doomed to give an $\Omega(n)$ competitive ratio, even for $k=3$. This means that $k$-chromatic instances require us to explore algorithms that are quite different from the known ones.

Let $R,B,G$ be three colored sets (red, blue, green), with $|R|=|B|=n/4$ and $|G|=n/2$. The cost matrix and the final sorted order are given below.

\begin{minipage}{0.4\textwidth}
\begin{center}
\begin{tabular}{c:ccc}
  - & R & B & G \\ \hdashline
   R & $n$ & $1$ & $2$ \\
    B & $1$ & $n$ & $2$ \\
   G &  $2$ & $2$ & $n$
\end{tabular}
\end{center}
\end{minipage}
\begin{minipage}{0.6\textwidth}
\begin{center}
    \[ \underbrace{R \ G \ R \ G\cdots R \ G}_{n/4 \text{ red and green}}  \ \ \underbrace{B \ G \ B \ G\cdots B \ G}_{n/4 \text{ blue and green}}\]
    \end{center}
\end{minipage}

The cost of the neighboring comparisons in sorted order is $2(n-1)$. The cheapest cost pair is red-blue, but if we forbid comparisons with the greens, then it takes an algorithm $\Omega(n^2)$ cost to find out that all reds are less than all blues, giving a competitive ratio of $\Omega(n)$.
However, treating the red and blue elements as elements of the same color, we obtain a perfectly interleaved instance of bipartite sorting.
Hence, Backbonesort~\cite{goswami2024instance} sorts this instance using $O(n\log n)$ comparisons with high probability.
Since each of these comparisons costs $2$, this gives a competitive ratio of $O(\log n)$.
Replacing the $2$ in the cost matrix by a $c>2$ still gives a $\Theta( \log n)$ competitive ratio for this algorithm, whereas the greedy algorithm (and the algorithm by Gupta and Kumar~\cite{gupta2001sorting}) would obtain a ratio of $\Omega(n/c)$.

While the algorithm by Jiang, Wang, Zhang and Zhang \cite{jiang2024algorithms} achieves a slightly better competitive ratio of $n^{5/6}$ for this instance, it can be seen that even with modifications, its competitive ratio cannot be better than $\sqrt{n}$ because the algorithm starts with a predictor that compares every vertex to $\sqrt{n}$ many random vertices, costing $n^{1.5}$. Furthermore, their algorithm finds a threshold $\tau$ and discovers (as a first step) $G_{\leq \tau}$ in $O((n w_{\tau}+n^{1.5})\tau)$ cost (treating all edges with costs at most $\tau$ identically) , where $w_{\tau}$ is the width of $G_{\leq \tau}$. Nevertheless, the above example can be extended to $k>3$ colors so that $G_{\leq \tau}$ has width ${\omega}(k)$, so that even if one were to get rid of the $n^{1.5}$ term, the competitive ratio would still be ${\omega}(k)$. \textit{This example opens up a new class of algorithms, that may need to make progress on all ${{k}\choose{2}}+k$ pairs of subproblems in parallel}.

Similarly, we do not see how to generalize the algorithm for two colors (InversionSort by Goswami and Jacob~\cite{goswami2024algorithm}). It has a competitive ratio of $O(\log^3 n)$, so we need to generalize (to $k>2$) and improve upon InversionSort (for $k=2$, we are aiming for a tight $\Theta(\log n)$ bound). Unfortunately, the analysis of InversionSort seems to inherently hit a $\Omega(\log^2 n)$ barrier, so even for $k=2$ it is unlikely to give us a tight bound. In \versiontext{Appendix~\ref{sec:inversionsortfails}}{the full version} we describe some difficulties in generalizing InversionSort to more than 2 colors.

\section{Overview of \budgetSort}\label{sec:overview}

We now describe the main ideas behind \budgetSort. The algorithm has two parts.
First, \equiSort (described next) sorts the different color classes within themselves, potentially using cheap comparisons with other colors.
Then \mergeColors (Section~\ref{sec:alg:mergeColors}) merges these sorted color classes. Since we will not see \mergeColors for a while, we quickly remark that we prove \versiontext{in Theorem~\ref{thm:BBMerge}}{in the full version} that it merges the $k$ chains of sorted colors with total cost $O(\nu(\pi) k\log n)$. This subroutine was shown by a rather complicated argument in Jiang, Wang, Zhang and Zhang \cite{jiang2024algorithms} who mention that the original algorithm by Gupta and Kumar~\cite{gupta2001sorting} is not useful for this purpose. However, our \mergeColors is indeed a simple generalization of the algorithm by Gupta and Kumar~\cite{gupta2001sorting}, and the proof of its competitive ratio very short. Thus modulo this simplification of merging sorted chains, the main technical novelty in this work is \equiSort, which we focus on next.

\vspace{2mm}
\begin{algorithm}[H]
\caption{\budgetSort}\label{alg:kchromsort}
\KwData{Color classes $V_1,\dots,V_k$, symmetric cost matrix $C=\{c_{\alpha,\beta}\}$}
\KwResult{Total order on all $n$ elements}
\SetKwFunction{Backbone}{Backbone}
\SetKwFunction{EquiSort}{EquiSort}
\SetKwFunction{MergeColors}{MergeColors}

$bb \leftarrow \Backbone(V_1,\dots,V_k,C)$ \tcp{initialize data structure}
\EquiSort($bb$) \tcp{sort color classes internally}
\Return \MergeColors{$bb$} \tcp{final cross-color merge}
\end{algorithm}

\subsection{\equiSort}

The input is a set $V=V_1 \sqcup \cdots \sqcup V_k$ where $|V|=n$, and a $k \times k$ symmetric cost matrix; here $V_{\beta}$ is the $\beta$th color class. The main workhorse in \budgetSort, \equiSort maintains a sorted partition of each color class into so called \emph{buckets}. That is, for a color class $\beta \in [k]$, $V_\beta= \sqcup_{j} B^{\beta}_{j}$ where for all $j$, all elements in $B^{\beta}_{j}$ are smaller than all elements in $B^{\beta}_{j+1}$. It refines this partition by splitting a bucket $B^{\beta}_{j}$ with a \emph{pivot} into successor buckets.
To orchestrate this, it relies on a data structure called the \emph{backbone}.

\begin{definition}[Backbone]\label{def:backbone}
    The \emph{backbone} \textsc{bb} consists of, for each color $\beta \in [k]$, a sorted linked list (called \emph{pivots})  $P_\beta \subset V_\beta$, and a separate sorted linked list of buckets $B^{\beta}_{j}$ that partition $V_\beta$ in sorted order as mentioned above.
    Each element (including pivots) has a pointer to the bucket it is currently contained in.
    For convenience, we regard each pivot list~$P_\beta$ as extended by two artificial pivots, $-\infty$ at the beginning and $+\infty$ at the end.
    These two artificial pivots do not belong to any bucket and require no comparisons.
\end{definition}

The basic step of \equiSort is a call to \textsc{SplitBucket}.
Given a bucket~$B_\beta$ and a target size~$L$, we try to split~$B_\beta$ using pivots of color~$\alpha$, which may equal~$\beta$.
We call the split \emph{good} if every resulting bucket has size at most~$L$.
Attempts that don't lead to a good split may leave us with a smaller bucket or new pivots for the next attempt.

The algorithm needs to decide in which order and how often to try each color.
A cheap color may have no pivot in the right place, as in the example of Section~\ref{sec:greedyfails}.
Each \emph{normal} iteration aims to shrink the largest bucket by a constant factor.
During such an iteration, EquiSort interleaves attempts with different colors, giving cheaper colors more frequent turns.
For example, while a bucket still needs splitting, a color with twice the comparison price gets roughly half as many turns.
Algorithm~\ref{alg:equiSort} implements this schedule with a priority queue.
Once the largest bucket is small enough, a final exhaustive pass replaces these repeated attempts.

\begin{algorithm}[H]
\caption{\textsc{EquiSort}($bb$)}\label{alg:equiSort}
\KwData{Backbone $bb$ (per-color buckets and pivots, see Definition~\ref{def:backbone})}
\KwConstants{$E=6/5$, $F=45$, $D_0=20$, $m=17$}
Exhaust all 0-cost comparisons between color classes -- adjusted buckets in $bb$\;
$L_0 \leftarrow \max\{D_0,m(\lfloor\log n\rfloor+1)\}$\;
\While{$bb.\text{max\_bucket\_size}()>1$}{
  $M \leftarrow bb.\text{max\_bucket\_size}()$\;
  $L \leftarrow \lfloor M/E \rfloor$\label{alg:equiSort:ratioSizes}\;
  SampleSize~$\leftarrow \lfloor\sqrt{F M}\rfloor$\;
  \If{$L \le L_0$\label{alg:equiSort:Dzero}\tcp{too small for splitting / sampling}}{
    $L \leftarrow 1$ \tcp{finalizing pass}\label{alg:equiSort:switchFinal}
    SampleSize~$ \leftarrow M$\;
  }
  $pq \leftarrow \text{priority queue of ordered pairs $(\beta,\alpha)$ with $c(\beta,\alpha)>0$, keyed by $c(\beta,\alpha)$}$\;
  \While{$pq$ not empty}{
    (cur\_cost,$\beta,\alpha) \leftarrow pq$.popMin()\label{alg:equiSort:costvalue}\;
    \ForEach{$\beta$-bucket $B_\beta$ with $|B_\beta|>L$}{
      \splitbucket{($bb,~L,~B_\beta,~\alpha,$~SampleSize)} \tcp{$\alpha == \beta$ allowed}
    }
    \If{ $\exists B_{\beta}$ with $|B_{\beta}|>L$ and $L>1$ }{
    \label{alg:equiSort:enqueue}
    $pq$.enqueue((cur\_cost+$c(\alpha,\beta),\beta,\alpha$))\;
    }
  }
}
\end{algorithm}

We start by using all zero cost comparisons: In the resulting DAG of comparisons, the colors decompose into ordered sequence of antichains, that we use as initial buckets.
In each normal iteration, \equiSort aims to reduce the size~$M$ of the largest bucket by a factor of~$E=6/5$.
We call buckets larger than the target size~$L=\lfloor M/E\rfloor$ \emph{big} and split them using pivots, typically of another color.

\equiSort derives its name from the way it balances attempts across colors.
In a normal iteration, the priority queue schedules the $z$-th turn of the ordered pair $(\beta,\alpha)$ at
\[
    z\,c(\beta,\alpha), \qquad z=1,2,\ldots,\quad c(\beta,\alpha)>0.
\]
On each turn we try to split every remaining big $\beta$-bucket using $\alpha$-pivots.
If any big $\beta$-bucket remains, we reinsert the pair with priority $(z+1)c(\beta,\alpha)$ (Line~\ref{alg:equiSort:enqueue}).
The reverse pair has its own queue entry when $\alpha\ne\beta$.

The priority counts the comparison price once per turn.
Actual expenditure depends on how many comparisons each attempt makes.
As we explain below, one attempt on a big bucket~$B_\beta$ uses $O(M)=O(|B_\beta|)$ comparisons, since $M<E|B_\beta|$.
Thus, up to queue value~$t$, the attempts with any one opposing color on a given bucket and its successive big descendants cost $O(Mt)$ in total.
Here is how a typical attempt works when $\alpha\ne\beta$.
Sections~\ref{sec:alg:splitbucket}--\ref{sec:alg:splashSelectBySample} give the details, including the case $\alpha=\beta$.

\begin{itemize}
    \item Retain the existing $\alpha$-pivots and add one pivot to each nonempty $\alpha$-bucket that lacks one.
    The order of the buckets tells us where to insert these pivots without further comparisons.
    \item Locate the median of a sample from $B_\beta$ among the $\alpha$-pivots and split $B_\beta$ at the two pivots bracketing it.
    This \emph{preparation} leaves at most two opposing $\alpha$-buckets to consider, those containing the delimiting pivots.
    \item If a big child remains and is prepared, sample up to $\lfloor\sqrt{FM}\rfloor$ elements from it and from each opposing bucket.
    Otherwise the attempt ends.
    \item Compare all sampled $\beta$-elements with all sampled $\alpha$-elements.
    Select a representative from each resulting $\alpha$-antichain strictly between the delimiting pivots and repeat the pivoting step with the enlarged pivot list.
\end{itemize}

\begin{figure}[bth]
\centering
\begingroup
\definecolor{ex_alpha}{RGB}{0,95,151}
\definecolor{ex_beta}{RGB}{181,77,0}
\def\exAlphaPoints{
    .5/0,
    1/5,
    3/0,
    5/3,
    7/0,
    7.8/1,
    9/1,
    10/0,
    11/3,
    12.5/5,
    12.7/0,
    12.9/1,
    13.1/1,
    13.3/0,
    13.5/1}

\def\exBetaPoints{
    .7/0,
    2/2,
    4/0,
    6/2,
    8/0,
    9.5/0,
    11.5/2,
    12/0}
\begin{tikzpicture}[
    ex_title/.style={anchor=west,font=\small\bfseries,inner sep=0pt},
    ex_note/.style={anchor=west,align=left,inner sep=0pt},
     ex_alpha_element/.style={rectangle,draw=ex_alpha,fill=ex_alpha,minimum size=3.6pt,inner sep=0pt},
    ex_alpha_selected/.style={diamond,draw=ex_alpha,fill=white,minimum size=4.6pt,inner sep=0pt},
    ex_beta_element/.style={circle,draw=ex_beta,fill=ex_beta,minimum size=3.6pt,inner sep=0pt},
    ex_alpha_bucket/.style={draw=ex_alpha,fill=ex_alpha!5,line width=.55pt,rounded corners=1.5pt},
    ex_beta_bucket/.style={draw=ex_beta,fill=ex_beta!5,line width=.55pt,rounded corners=1.5pt},
    ex_alpha_antichain/.style={draw=ex_alpha,fill=ex_alpha!9,line width=.5pt,dashed,rounded corners=8pt},
    ex_beta_antichain/.style={draw=ex_beta,fill=ex_beta!9,line width=.5pt,dashed,rounded corners=8pt},
    ]
\begin{scope}[yshift=7cm]
    \node[ex_note] at (0,2.3) {1. Initially, the two $\alpha$-buckets need not contain any pivots.};
    \draw[ex_alpha_bucket](.15,1.1) rectangle (7.25,1.9);
    \node[ex_note] at (2,1.5) {$\alpha$};
    \draw[ex_alpha_bucket](7.45,1.1) rectangle (14.15,1.9);
    \draw[ex_beta_bucket](.55,0.1) rectangle (12.55,1);
    \node[ex_note] at (2.2,.5) {bucket $B$ };
    \node[ex_note] at (4.4,.5) {color $\beta$};
    \foreach \x/\s in \exAlphaPoints \node[ex_alpha_element] at (\x,1.5) {};
    \foreach \x/\s in \exBetaPoints \node[ex_beta_element] at (\x,.55) {};
\end{scope}
\begin{scope}[yshift=4cm]
    \node[ex_note] at (0,2.3) {2. Select $p_0,q_0$, one per $\alpha$-bucket, and prepare $B$ with \textsc{PivotSplit}.};
    \draw[ex_alpha_bucket](.15,1.1) rectangle (7.25,1.9);
    \draw[ex_alpha_bucket](7.45,1.1) rectangle (14.15,1.9);
    \draw[ex_beta_bucket](.55,0.1) rectangle (.85,1);
    \draw[ex_beta_bucket](1.15,0.1) rectangle (12.55,1);
    \foreach \x/\s in \exAlphaPoints {\ifnum\s<5 \node[ex_alpha_element] at (\x,1.5) {};\fi}
    \foreach \x/\s in \exBetaPoints \node[ex_beta_element] at (\x,.55) {};
    \foreach \x/\s in \exAlphaPoints {\ifnum\s=5 \node[ex_alpha_selected] at (\x,1.5) {};\fi}
    \node[ex_note,anchor=south] at (1,1.6) {$p_0$};
    \node[ex_note,anchor=south] at (12.5,1.6) {$q_0$};
    \node[ex_note] at (2.2,.78) {prepared bucket $B'$};
\end{scope}
\begin{scope}[yshift=2cm]
    \node[ex_note] at (0,1.65) {3. Sample from $B'$ and both $\alpha$-buckets, retaining $p_0,q_0$.\\
    Compare all sampled $\alpha$--$\beta$ pairs to obtain the antichains below.};
    \draw[ex_alpha_antichain](.15,.25) rectangle (1.25,1.1);
    \draw[ex_alpha_antichain](3.15,.25) rectangle (5.25,1.1);
    \draw[ex_alpha_antichain](7.45,.25) rectangle (11.25,1.1);
    \draw[ex_alpha_antichain](12.25,.25) rectangle (14.15,1.1);
    \draw[ex_beta_antichain](1.35,0.3) rectangle (2.35,1.1);
    \draw[ex_beta_antichain](5.55,0.3) rectangle (6.85,1.1);
    \draw[ex_beta_antichain](11.35,0.3) rectangle (11.95,1.1);
    \foreach \x/\s in \exAlphaPoints {\ifnum\s>0 \node[ex_alpha_element] at (\x,.675) {};\fi};
    \foreach \x/\s in \exAlphaPoints {\ifnum\s>2 \node[ex_alpha_selected] at (\x,.675) {};\fi};
    \foreach \x/\s in \exBetaPoints {\ifnum\s=2 \node[ex_beta_element] at (\x,.7) {};\fi};
    \node[ex_note,anchor=north] at (1,.56) {$p_0$};
    \node[ex_note,anchor=north] at (5,.56) {$p_1$};
    \node[ex_note,anchor=north] at (11,.56) {$p_2$};
    \node[ex_note,anchor=north] at (12.5,.56) {$q_0$};
    \node[ex_note] at (0,-.3) {Select one pivot from each internal $\alpha$-antichain: here $p_1,p_2$.\\
    On the right, a central element was sampled, but $p_2$ is near the end of the antichain.};
\end{scope}
\begin{scope}[yshift=-1.3cm]
    \node[ex_note] at (0,2.3) {4. A second \textsc{PivotSplit} uses the new pivots to split $B'$.};
    \draw[ex_alpha_bucket](.15,1.1) rectangle (7.25,1.9);
    \draw[ex_alpha_bucket](7.45,1.1) rectangle (14.15,1.9);

    \draw[ex_beta_bucket](.55,0.1) rectangle (.85,1);
    \draw[ex_beta_bucket](1.15,0.1) rectangle (4.55,1);
    \draw[ex_beta_bucket](5.15,0.1) rectangle (10.55,1);
    \draw[ex_beta_bucket](11.15,0.1) rectangle (12.55,1);

    \foreach \x/\s in \exAlphaPoints {\ifnum\s<3 \node[ex_alpha_element] at (\x,1.5) {};\fi}
    \foreach \x/\s in \exBetaPoints \node[ex_beta_element] at (\x,.55) {};
    \foreach \x/\s in \exAlphaPoints {\ifnum\s>2 \node[ex_alpha_selected] at (\x,1.5) {};\fi}
    \node[ex_note,anchor=south] at (1,1.6) {$p_0$};
    \node[ex_note,anchor=south] at (5,1.6) {$p_1$};
    \node[ex_note,anchor=south] at (11,1.6) {$p_2$};
    \node[ex_note,anchor=south] at (12.5,1.6) {$q_0$};
\end{scope}
\end{tikzpicture}
\endgroup
\caption{\small{One attempt to split a $\beta$-bucket using color~$\alpha$.
Blue squares are $\alpha$-elements, orange circles are $\beta$-elements, and hollow diamonds mark selected $\alpha$-pivots. Solid outlines denote buckets; dashed outlines denote antichains.
The horizontal positions show the true order, which is unknown to the algorithm.
Preparation with $p_0,q_0$ removes only one element of~$B$, leaving~$B'$; it could also leave~$B$ unchanged.
The sample comparisons order the monochromatic antichains, but do not order elements within an antichain.
We randomly select one representative from each $\alpha$-antichain strictly between $p_0$ and $q_0$; additional such antichains would each supply a pivot.
Only $\alpha$-pivots are selected, avoiding the need to locate new $\beta$-pivots among the existing ones.}}
\label{fig:runex}
\end{figure}
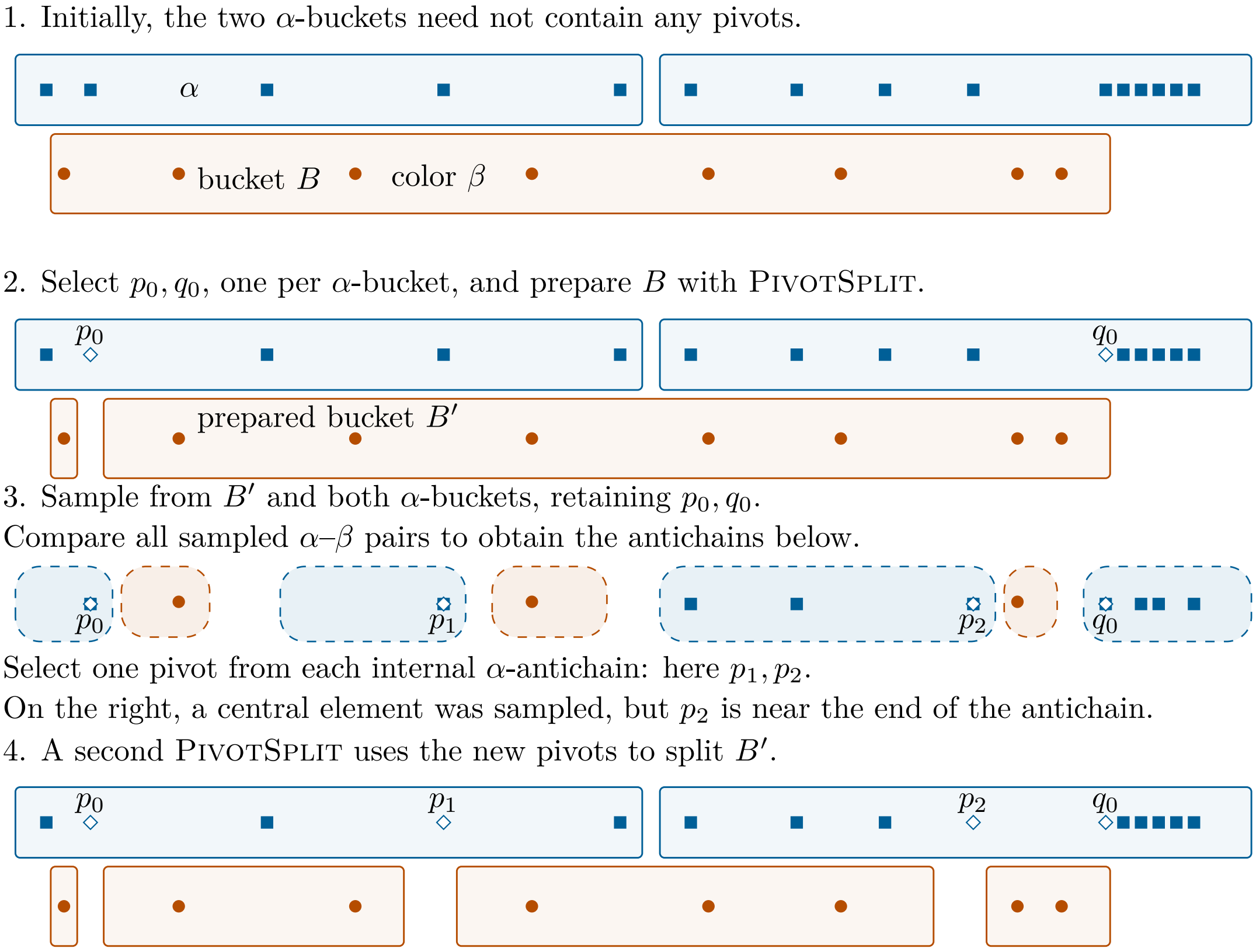

We refer the reader to Figure~\ref{fig:runex}, that follows one attempt to split a $\beta$-bucket~$B$ using color~$\alpha$.

We choose $L_0=\max\{D_0,m(\lfloor\log n\rfloor+1)\}$ so that every big bucket in a normal iteration has more than~$D_0$ elements and more than~$m\log n$ elements.
Once the target size~$L$ is at most~$L_0$, we set $L=1$ and perform a final exhaustive pass over the color pairs without reinserting them into the queue (Line~\ref{alg:equiSort:Dzero} of Algorithm~\ref{alg:equiSort}).

\subsection{High-level analysis}\label{sec:highlevelanalysis}

We temporarily treat \textsc{SplitBucket} as a black box and derive the main theorem from three bounds on the cost of \equiSort.
These bounds motivate the design of \textsc{SplitBucket}.
Readers who prefer to see the algorithm first can read Sections~\ref{sec:alg:splitbucket}--\ref{sec:alg:splashSelectBySample} now and then return here.

We first distinguish the two kinds of iterations of the outer loop of \equiSort.

\EquiSortStatement{NormalIteration}

It is easy to see that the number of normal iterations is $O(\log n)$ deterministically\versiontext{ (Lemma~\ref{lem:iterations})}{}, simply because we move to the next normal iteration only after all big buckets undergo a \emph{good split}, as defined next.

\EquiSortStatement{BigDescendants}

For the analysis, we attribute the cost of all attempts to split~$B$ and its big descendants during this iteration to~$B$ itself.
At the start of the next normal iteration, we repeat this accounting with the then-current big buckets.

\noindent\textbf{A lower bound for sorting within colors.}
Consider two consecutive elements $x<y$ in the order of color~$\beta$, which we denote by~$\pi_\beta$.
We can compare them directly or establish their order through elements strictly between them.
In the latter case, the first comparison on a path from~$x$ to~$y$ must compare~$x$ with such an element.
The cheapest comparison of~$x$ with an element in $(x,y]$ thus gives a lower bound for separating this pair.
Including~$x$ in the interval below leaves the minimum unchanged, since $x$ and $y$ have the same color.

\EquiSortStatement{SeparationMeasure}

\EquiSortStatement{SeparationLowerBound}

To see this, charge each separation edge $(x,y)$ to the Hamiltonian edge leaving~$x$.
Its other endpoint lies in $(x,y]$, so it costs at least the separation measure of $(x,y)$.
The charges go to distinct edges because each element starts at most one separation edge.

We will handle big buckets in normal iterations differently from the final iteration. Note that by Definition~\ref{def:descendants}, for any big bucket B, its separation measure remains fixed throughout a normal iteration. In both scenarios, the goal will be to show that the comparison cost accumulated in an iteration can be related to the separation measure at the beginning of this iteration.

\EquiSortStatement{SplittingCost}

We bound the expected cost of splitting one big bucket, then give a high-probability bound for all normal iterations together.
The exhaustive final iteration has a separate deterministic bound.
Together with \versiontext{Theorem~\ref{thm:BBMerge}}{the merge bound in Section~\ref{sec:alg:mergeColors}}, these three bounds imply Theorem~\ref{thm:main}.
Section~\ref{sec:splitguarantees} proves the first bound and sketches the second.
\versiontext{Appendix~\ref{sec:analysis} gives}{The full version gives} the complete proofs.

\EquiSortStatement{BigBucketCost}

\EquiSortStatement{NormalIterationsCost}

\EquiSortStatement{FinalIterationCost}

\begin{proof}[Proof of Theorem~\ref{thm:main}]
    By Theorem~\ref{thm:bigbucket}, the expected cost of splitting a big bucket~$B$ in a normal iteration is $O(k\mu(B))$.
    The big buckets at the beginning of the iteration are disjoint, so their separation measures sum to at most~$\mu(\pi)$.
    Since there are at most $\lceil\log_E n\rceil$ normal iterations, their total expected cost is $O(k\mu(\pi)\log n)$ by linearity of expectation.
    By Theorem~\ref{thm:allnormaliterations}, the same bound holds with probability at least $1-1/n$.

    By Theorem~\ref{thm:overallFinal}, the final iteration costs $O(k\mu(\pi)\log n)$ deterministically.
    Using $\mu(\pi)\le\nu(\pi)$ from Lemma~\ref{lem:sep-measure-vs-nu} and adding the deterministic merge cost from \versiontext{Theorem~\ref{thm:BBMerge}}{Section~\ref{sec:alg:mergeColors}} gives both claimed bounds.
\end{proof}

\subsection{Trying to split big buckets: \textsc{SplitBucket}}\label{sec:alg:splitbucket}

We now examine how \equiSort achieves the cost bounds for normal iterations (Theorems~\ref{thm:bigbucket} and~\ref{thm:allnormaliterations}).
We begin with a single attempt to split~$B_\beta$ using color~$\alpha$.
In a normal iteration we sample for two different purposes.
First, \textsc{PivotSplit} locates the median of a sample from~$B_\beta$ among the existing $\alpha$-pivots.
If a big child remains and has been located between consecutive pivots, we call it \emph{prepared}.
For such a child we take fresh samples to discover new pivots, using \textsc{SelectBySample} for two different colors and \textsc{SelectMono} for a single color.
The parameter \textsc{SampleSize} controls this second sampling step.
Finally, we try the split again with the enlarged pivot list.

\begin{algorithm}[H]
\caption{\textsc{SplitBucket}($bb,~L,~B_{\beta},~\alpha,~$SampleSize)}\label{alg:splitBucket}
\KwData{Sizelimit~$L$, Bucket $B_\beta$ of color $\beta$; color $\alpha$}
\KwResult{$B_\beta$ is attempted to be split into smaller buckets}
\SetKwFunction{PivotSplit}{PivotSplit}
\SetKwFunction{SelectBySample}{SelectBySample}
\SetKwFunction{SelectMono}{SelectMono}

$({\rm prepared},{\rm unprepared}) \leftarrow $\PivotSplit{$bb,~B_\beta,~\alpha,~L$}\label{alg:splitBucket:firstSplitBigBeta}\;
\tcp{At most one eligible child in a normal iteration}
\ForEach{bucket $B'_\beta \in {\rm prepared}$ with $|B'_\beta|>L$}{
  \eIf{$\alpha \ne \beta$}{
    \SelectBySample{$bb,~B'_\beta,~\alpha$, SampleSize}\label{alg:splitBig:splitSelectBySample}\;
  }{
    \SelectMono{$bb,~B'_\beta$, SampleSize}\;
  }
  \PivotSplit{$bb,~B'_\beta,~\alpha,~L$}\label{alg:splitBig:secondSplitBigBeta} \tcp{use the new $\alpha$-pivots}
}
\end{algorithm}
Both calls to \textsc{PivotSplit} update the backbone and return the prepared and unprepared children of the input bucket. A child is prepared when it has been classified between consecutive $\alpha$-pivots used by this call.
In a normal iteration, at most one child is big; if it is unprepared, the attempt ends and it can be retried later. In the final pass ($L=1$), preparation is exhaustive, and every non-singleton child is processed by the loop above.
When the other arguments are clear, we abbreviate calls by specifying only the bucket and the opposing color.

\subsection{\textsc{PivotSplit}} \label{sec:alg:pivotsplit}

Before using color~$\alpha$, we retain all existing $\alpha$-pivots.
In each nonempty $\alpha$-bucket that has none, we choose an arbitrary element as a pivot without making any comparisons.
For example, we may take the first element in storage order or choose one uniformly at random.
Whenever we split at a pivot that belongs to the bucket, this pivot forms a singleton bucket.

When finalising, that is for $L=1$, \textsc{PivotSplit} classifies every element of~$B_\beta$ among all current $\alpha$-pivots by binary search, using $O(|B_\beta|\log n)$ comparisons. It splits at every such pivot, returning all resulting children.

Otherwise, for $L>1$, we sample $\lfloor |B_\beta|/\log n\rfloor$ elements of~$B_\beta$ uniformly without replacement and classify them among the $\alpha$-pivots by binary search.
Since $|B_\beta|>L>L_0$, the sample contains at least $m=17$ elements.
For an even sample size we use the upper median.
If the sample median is itself an $\alpha$-pivot, we split~$B_\beta$ at this pivot.
Otherwise the classifications identify the two consecutive $\alpha$-pivots delimiting the sample median, and we split~$B_\beta$ at both pivots.
In either case we use at most $2|B_\beta|$ further comparisons.

\subsection{SelectBySample and SelectMono}\label{sec:alg:splashSelectBySample}

Throughout this section, all samples are drawn uniformly without replacement from the current bucket, using fresh randomness for each sample, including in repeated splitting attempts.

For a prepared $\beta$-bucket~$B_\beta$ with delimiting pivots~$p_\alpha,q_\alpha$, \textsc{SelectBySample} samples from~$B_\beta$ and from each of the at most two $\alpha$-buckets containing those pivots.
The artificial pivots~$-\infty$ and~$+\infty$ do not belong to any bucket.
From each such bucket~$D$ we draw $\min\{\textsc{SampleSize},|D|\}$ elements.
In normal iterations, \textsc{SampleSize}$=\lfloor\sqrt{FM}\rfloor$; in the final pass, \textsc{SampleSize}$=M$, so every element is sampled.
In addition to the uniform samples, we retain the delimiting pivots in~$V_\alpha$.
Their comparisons with the sampled elements of~$B_\beta$ are already known from the preparation step.
All comparisons between sampled $\alpha$- and $\beta$-elements form a DAG, which we decompose into ordered monochromatic antichains; we select one new pivot from each $\alpha$-antichain strictly between~$p_\alpha$ and~$q_\alpha$.
This uses at most $2(\textsc{SampleSize})^2$ new comparisons, which is $O(|B_\beta|)$ in normal iterations.
We don't select elements of color~$\beta$ (from the antichains) because it is unclear how they relate to already selected $\beta$-pivots.

For $\alpha=\beta$, \textsc{SelectMono} samples up to \textsc{SampleSize} elements from~$B_\beta$, sorts them and selects them as pivots. In the final pass, it therefore sorts and selects the whole bucket. The sorting can use mergesort, which never compares the same pair twice.

\subsection{Completing the analysis of \equiSort: SplitBucket's guarantees}\label{sec:splitguarantees}

Fix a big bucket~$B$ of color~$\beta$ at the start of a normal iteration.
To bound its expected splitting cost (Theorem~\ref{thm:bigbucket}), we first ask how much we must spend to finish splitting~$B$ with probability at least~$1/2$.

We need a price threshold that serves two purposes.
Enough separation edges should admit a separator at or below this price to make progress likely.
At the same time, if a constant fraction of the separation edges cost at least this much, we can charge one attempt per affordable color to $O(k\mu(B))$.
We obtain both properties by taking the upper quartile of the separation costs.
Set $P:=3/4$.

\EquiSortStatement{CriticalCost}

Throughout this normal iteration, we keep the original bucket~$B$ and its critical cost~$C_B$ fixed. Until all its descendants are small, we follow its unique big descendant~$B'\subseteq B$. The useful sets defined below, and their defining ranks, refer to the original~$B$.

\EquiSortStatement{CriticalColorRound}

We remark that \equiSort is oblivious to the critical cost, or the current critical color round. The reason for the term ``critical'' becomes clear in the next lemma.

\EquiSortStatement{CriticalRoundSuccess}

\noindent Assuming the correctness of Lemma~\ref{lem:critical-is-half} for now, we show how to prove Theorem~\ref{thm:bigbucket}.

\EquiSortStatement{CumulatedColorCost}

\begin{proof}
    For each color~$\alpha$, the sum of the terms $c(\beta,\alpha)$ in this sequence is at most the last queue value extracted for $(\beta,\alpha)$, which is at most $iC_B$. Summing over at most~$k$ colors proves the claim.
\end{proof}

Next, we define the constant $S := 1/(1-P-1/D_0) = 1/(1-3/4-1/20) = 5$.

\EquiSortStatement{SplittingBudget}
\begin{proof}
    The next lemma, Lemma~\ref{lem:PinCardinality} proves that there are at least $(1-P-1/D_0)|B|$ edges with cost at least~$C_B$ in~$B$.
    Hence, the separation measure of~$B$ is at least $\mu(B) \ge C_B (1-P-1/D_0)|B| = C_{B}|B|/S$.
\end{proof}

\EquiSortStatement{CriticalCostCardinality}

\noindent\textbf{Proof of Theorem~\ref{thm:bigbucket}:} In a normal iteration, one call to \textsc{SplitBucket} on a big descendant of~$B$ performs $O(|B|)$ comparisons.
By Lemmas~\ref{lem:cumulatedColorCost} and~\ref{lem:splittingBudgetJustified}, if splitting finishes in critical color round~$I$, the total cost is $O(kIC_B|B|)=O(kI\mu(B))$.
Lemma~\ref{lem:critical-is-half} applies after every unsuccessful history, so $\Pr[I>i]\le 2^{-i}$ for all $i\ge0$. Hence $\mathrm{E}[I]=\sum_{i\ge0}\Pr[I>i]\le2$, and the expected cost is $O(k\mu(B))$. Thus, it remains to prove Lemma~\ref{lem:critical-is-half}.

\subsubsection{Proof of Lemma~\ref{lem:critical-is-half}: supporting lemmata}

We analyze the splitting attempt of Algorithm~\ref{alg:splitBucket} in four parts, focusing on progress rather than comparison cost.

\begin{enumerate}
    \item Lemma~\ref{lem:splitBetaAlphaLinear} shows that with probability at least~$17/18$, \textsc{PivotSplit} either splits~$B$ well or prepares the remaining big child.
    On this event, if the list already contains a good $\alpha$-pivot for~$B$, the split is good.
    \item Lemma~\ref{lem:selectmono} shows that when monochromatic comparisons become cheap, \textsc{SelectMono} also selects a good pivot with constant probability.
    \item If monochromatic comparisons are too expensive, we consider the attempts with all cheap colors in a critical color round.
    The key point is that the useful elements may be distributed over many colors.
    \item Section~\ref{sec:everythingtogether:overview} puts everything together to complete the proof of Lemma~\ref{lem:critical-is-half}.
\end{enumerate}

\noindent Next, in order to talk about good splits, we introduce the concept of rank.

\EquiSortStatement{RelativeRank}

\EquiSortStatement{RelativeRankOrder}

\EquiSortStatement{GoodPivot}

\EquiSortStatement{PivotSplitSuccess}

The next lemma considers the case that \textsc{SelectMono} is called in a critical color round.

\EquiSortStatement{SelectMonoSuccess}

In a normal iteration, every big bucket~$B$ satisfies $|B|>L>L_0\ge D_0$.
Thus rounding a rank interval to integer positions costs us at most a fraction $1/D_0$ of the bucket.

 In what follows, the color of $B$ is $\beta$. We start by counting good pivots inside $B$, and good ``separation edges'' inside $B$ (recall Definition~\ref{def:separationMeasure}); the latter will be used to find good pivots outside $B$.

\EquiSortStatement{RankIntervalCardinality}

Observe that sampling an element~$p$ of a cheap color~$\alpha\ne\beta$ that would split~$B$ well does not yet guarantee a good split.
It may well be that \textsc{SelectBySample} selects some other element of the same $\alpha$-antichain as a pivot.
We therefore also seek two sampled elements $v,w\in B$ with $v<p<w$, both inside the good rank interval $[r_E,1-r_E]$.
Every member of that antichain compares the same way with $v$ and~$w$, so any representative lies between them and is a good pivot.

We divide the good rank interval into three parts.
The outer intervals define two sets $U^-_B,U^+_B\subseteq B$ from which we want to sample $v$ and~$w$, respectively.
The middle interval defines the set~$U^*_B$ of cheap separators of colors other than~$\beta$.
We make this interval wider to allow for up to $(1-P)|B|$ separation edges of cost greater than~$C_B$.

\EquiSortStatement{UsefulFraction}

\EquiSortStatement{UsefulSets}
\EquiSortStatement{UsefulSetCardinality}

\EquiSortStatement{UsefulSamplesSelectPivot}

We next bound the probability that a sample misses a given set of elements.

\EquiSortStatement{SampleMissProbability}

\subsubsection{Completing the proof of Lemma~\ref{lem:critical-is-half}}\label{sec:everythingtogether:overview}

Fix the history before the critical color round, and suppose that~$B$ still has a big descendant.
The original bucket~$B$, its critical cost~$C_B$ and its useful sets remain fixed throughout the round.
Since all zero-cost comparisons have already been exhausted, $C_B>0$.
As long as a big descendant remains, every color~$\alpha$ with $0<c(\beta,\alpha)\le C_B$ is tried at least once in this round.
Indeed, successive queue entries for $(\beta,\alpha)$ are spaced by $c(\beta,\alpha)$, at most the length~$C_B$ of the round.

First, suppose $c(\beta,\beta)\le C_B$.
In the monochromatic attempt, the first \textsc{PivotSplit} either finishes the split or prepares the big child with probability at least~$17/18$.
If a prepared big child remains, \textsc{SelectMono} selects a good pivot for it with conditional probability at least~$17/18$ by Lemma~\ref{lem:selectmono}.
Given such a pivot, the final \textsc{PivotSplit} finishes the split with probability at least~$17/18$ by Lemma~\ref{lem:splitBetaAlphaLinear}.
Thus the attempt succeeds with probability at least $(17/18)^3>1/2$.

It remains to consider $C_B<c(\beta,\beta)$.
Observe that the useful elements remain available after earlier unsuccessful attempts.
Every bucket is an interval in the order of its color.
Each element of $U^-_B\cup U^+_B$ splits the original~$B$ into sides of size at most~$L$, so a big descendant cannot lie entirely on one side of it.
Consequently, both sets remain in every big descendant~$B'$, and each has size at least $r_u|B|\ge r_u|B'|$.

For each color~$\alpha\ne\beta$ with $0<c(\beta,\alpha)\le C_B$, let $g_\alpha=|U^{(\alpha)}_B|$ denote the number of useful separators of color~$\alpha$ for the original bucket~$B$.
Since we have exhausted all free comparisons, no element of~$U^*_B$ has a color~$\alpha$ with $c(\beta,\alpha)=0$.
Thus Lemma~\ref{lem:UatLeastru} gives $\sum_\alpha g_\alpha=|U^*_B|\ge r_u|B|$, even though some of the $g_\alpha$ may be zero.
With $h$ as in Lemma~\ref{lem:selectbysample}, let $q_\alpha=\exp(-h g_\alpha/M)$.

Consider an attempt with color~$\alpha$, conditional on its entire previous history.
Suppose that the event in Lemma~\ref{lem:splitBetaAlphaLinear} occurs for the first \textsc{PivotSplit} and that a big child~$B'$ remains.
Since each $p\in U^{(\alpha)}_B$ is a good separator of~$B$, the big child~$B'$ must contain elements on both sides of~$p$.
As $B'$ is prepared, every such~$p$ lies between the two consecutive $\alpha$-pivots delimiting~$B'$.
Since every $\alpha$-bucket contains a pivot, all these elements belong to the at most two $\alpha$-buckets sampled by \textsc{SelectBySample}.
Let $D_i$ be the distinct $\alpha$-buckets sampled in this call and let $X_i=D_i\cap U^{(\alpha)}_B$.
Then $\sum_i|X_i|=g_\alpha$.
Conditional on the history up to this sampling step, the samples from the $D_i$ are independent.
By Lemma~\ref{lem:selectbysample} and $|D_i|\le M$, the probability of missing all elements of~$U^{(\alpha)}_B$ is at most
\[
    \prod_i\exp\!\left(-h\frac{|X_i|}{|D_i|}\right)
    \le \exp\!\left(-\frac{h}{M}\sum_i|X_i|\right)
    =q_\alpha.
\]
Independently of these $\alpha$-samples, the sample from~$B'$ hits both $U^-_B$ and $U^+_B$ with probability at least $1-2/9=7/9$, by Lemma~\ref{lem:selectbysample} and a union bound.
On these events, Lemma~\ref{lem:usefulElementsSelect} supplies a good pivot, so the final \textsc{PivotSplit} finishes the split with probability at least~$17/18$.
Accounting also for the first \textsc{PivotSplit}, which may already finish the split, we obtain a conditional success probability of at least
\[
    \left(\frac{17}{18}\right)^2\frac79(1-q_\alpha)
    =\frac{2023}{2916}(1-q_\alpha)
    \ge\frac23(1-q_\alpha).
\]

Now consider the first attempt with each such color in queue order.
All intervening attempts either finish the split or preserve the properties just established.
Applying the conditional failure bound successively gives
\[
    P[\text{critical color round fails}]
    \le \prod_\alpha\left(\frac13+\frac23q_\alpha\right)
    \le \frac13+\frac23\prod_\alpha q_\alpha.
\]
The second inequality follows by induction from
$(1-a+ax)(1-a+ay)\le1-a+axy$ for $a,x,y\in[0,1]$.
Using our bound on $\sum_\alpha g_\alpha$ and $|B|\ge M/E$, we obtain
\[
    \prod_\alpha q_\alpha
    =\exp\!\left(-\frac{h}{M}|U^*_B|\right)
    \le e^{-h r_u/E}\le e^{-20/9}<1/9.
\]
The conditional failure probability of the round is consequently at most
$1/3+(2/3)(1/9)=11/27<1/2$, proving Lemma~\ref{lem:critical-is-half}.

To show the high probability bound (Theorem~\ref{thm:allnormaliterations}), we charge the cost of \equiSort to the (at most $n$) separation edges of $\pi$ instead of to the $O(n \log n)$ buckets, and by bounding, for a single separation edge, its cost \emph{summed over all normal iterations at once}, rather than bounding its cost in one iteration and summing over the iterations as in the argument for the expected cost.

\subsection{Merging the sorted color classes: MergeColors}\label{sec:alg:mergeColors}

Once \equiSort has sorted the color classes, we have $k$ sorted chains that we would like to merge. The following algorithm performs this, with a total cost at most $O(\nu(\pi)k \log n)$ (\versiontext{see Theorem~\ref{thm:BBMerge}}{see the full version for the proof}).

\SetKwFunction{RoundPairs}{RoundPairs}
\SetKwFunction{ExpSearch}{ExpSearch}
\SetKwFunction{InitMerge}{InitMerge}
\SetKwFunction{NextMaximal}{NextMaximal}
\SetKwFunction{AddEdge}{AddEdge}

\begin{algorithm}[H]
\caption{MergeColors($bb$)}\label{alg:mergeColors}
\KwData{$bb$: sorted color classes as arrays, some additional cross color comparisons}
\KwResult{Total order of all $n$ elements}
Perform all 0-cost comparisons\;
\lIf{the total order is already determined}{\Return{the total order encoded by the partial order}}
$i \leftarrow$ such that $2^i\le$ smallest positive finite cost $< 2^{i+1}$\;
\While{the total order is not yet determined}{
  $P \leftarrow$ {all unordered {cross-color} pairs with cost in $[2^i,2^{i+1})$}\;
  $\M=$\InitMerge{$bb,~P$} \tcp{poset of possible cmps (GK), edges: done cmps}
  $(a,b) \leftarrow$ $\M.$\NextMaximal{}\;
  \While{$(a,b)$}{
    compare $a$ with $b$ \tcp{pay current cost roughly $2^i$}
    \lIf{$a<b$}{\textbf{let} $x\gets a$, $y\gets b$}
    \lElse{\qquad\qquad\textbf{let} $x\gets b$, $y\gets a$}\label{alg:mergeColors:xy}
    \tcp*[l]{$x<y$, locate $x$ among color~$\alpha$ of $(y)$}
    $\E \leftarrow$ \ExpSearch{color class $\alpha$, position of $y$, element $x$}\;
    update $\M$:\;
    \quad\lIf{$\E: \mathrm{pred}_{\alpha}(x)$ exists}{$\M.$\AddEdge{$\mathrm{pred}_{\alpha}(x), \rightarrow x$}}
    \quad\lIf{$\E: \mathrm{succ}_{\alpha}(x)$ exists}{$\M.$\AddEdge{$x \rightarrow \mathrm{succ}_{\alpha}(x)$}}
    $(a,b) \leftarrow$ \NextMaximal{}\;
  }
  $i \leftarrow i\!+\!1$ \tcp{advance to the next (doubled) cost round (could jump to first non-empty)}
}
\Return{the total order encoded by the partial order}\;
\end{algorithm}

We allude to the sorting algorithm of Gupta and Kumar~\cite{gupta2001sorting} and assume costs are powers of two. Their algorithm  provides an $O(n)$ competitive ratio for arbitrary costs, and can be viewed as an algorithm that merges $k=n$ chains, with each original chain being a singleton. It can be interpreted as performing generalized merging rounds, one for each class of costs in increasing order of cost.
Classical binary merging (from large to small) performs the comparison between the two largest not yet (implicitly) compared elements.
Gupta and Kumar generalize this by defining, for ordered pairs of vertices that are not yet (implicitly) compared, a partial order $(a,b) \prec (x,y)$ if, by already performed comparisons, $a\le x$ and $b \le y$ and $(a,b)\neq(x,y)$.
Then, their next edge to query is (among the edges of current cost) a maximal element in this partial order, i.e.,
an edge $(a,b)$ cannot be queried first, if there exists an edge~$(x,y)$ with $(a,b)\prec(x,y)$.
We use the same tie breaking rule to perform one comparison, but additionally perform a binary search in the sorted color class, as detailed in Algorithm~\ref{alg:mergeColors}.

\InitMerge{} builds the poset $\M$ described above (the not-yet-implied cross-color pairs, ordered by the Gupta--Kumar relation $\prec$) from the sorted color classes and any already known order-edges.
We implement~$\prec$ in \NextMaximal{} using the incremental data structures described in~\cite{tunc2024cssts}.
\NextMaximal{} returns a maximal pair of $\M$ under $\prec$, or \textsc{None} once $\M$ has no unqueried pairs left, ending the round.
\ExpSearch{} is the galloping/exponential search that locates the successor of a given element in another color's sorted chain, also identifying its predecessor if one exists.
It supplies the two new order-edges added after each comparison and, together with the selected comparison, forms the unit of cost charged to the Hamiltonian in \versiontext{Theorem~\ref{thm:BBMerge}}{the proof of the merge bound}.

We remark that if there are pairs of colors that have a cost of 0 to compare, we merge them as a preprocessing step.

\section{Conclusion}

We analyzed the $k$-chromatic setting of sorting with priced information (arbitrary costs), and gave an algorithm \budgetSort with competitive ratio $O(k \log n)$. As mentioned, previously even the case for $k=2$, posed by the seminal paper~\cite{charikar2002query} that introduced this problem, was open.

Several open problems remain. First, the search for an $\omega(\log n)$ lower bound on \emph{any} instance would be a major development in our understanding of the problem. For the $k$-chromatic instance, any lower bound of the form $\Omega(f(k) \log n)$ would be interesting, as would a lower bound on the $\{1,\infty\}$ setting. In terms of upper bounds, a natural problem is to analyze the $k$-chromatic setting where the underlying order is not necessarily a total order, and one wants an \emph{instance-optimal} algorithm. Finally, \budgetSort belong to a new class of non-greedy, BFS-style, algorithms for this problem. Whether similar ideas can be used to improve the competitive ratio in either the setting with~$W$ distinct costs as in~\cite{jiang2024algorithms}, or the $\{1,\infty\}$ setting as in~\cite{6108244}, remains an interesting open problem.

\ifdefined\KCSFullVersion
  \clearpage
  \appendix

\section{Complete Proof: Analysis of \budgetSort (Algorithm~\ref{alg:kchromsort})}\label{sec:analysis}

For convenience, we present the complete analysis of \budgetSort. The goal is to relate the cost of \budgetSort to the lower bound of having to compare neighboring elements in the underlying sorted order. The sorted order corresponds to a Hamiltonian in a DAG, that we define below.

\vspace{3mm}\noindent \textbf{DAG and Hamiltonian:} Recall that the input is a disjoint union of sets $V=V_1 \sqcup \cdots \sqcup V_k$, with each $\gamma \in [k]$ being the ``color'' to the corresponding color class $V_\gamma$, and a $k \times k$ symmetric nonnegative cost matrix~$C$ (entries are allowed to be $\infty$), where $\sum_{\gamma=1}^{k} |V_\gamma|=n$ and $k <n$.
For $\gamma,\eta \in [k]$, $c(\gamma,\eta)$ denotes the entry in the $\gamma$ row and $\eta$ column of $C$, and this is the cost to compare a vertex in $V_\gamma$ to a vertex in~$V_\eta$. For two elements $x,y \in V$, we write $c(x,y)=c(\mathrm{color}(x),\mathrm{color}(y))$.
A total order on the $n$ vertices is promised, which naturally defines a transitively closed complete DAG on~$n$ vertices: if $u <v$ the DAG contains the directed edge from $u$ to~$v$.
This DAG contains a directed Hamiltonian path~$H$ representing the sorted order. We assume that all its edges have finite costs (otherwise sorting is impossible), and refer to them as ``edges of the Hamiltonian''. Let $\pi$ denote the (unknown) total order on the $n$ elements. The goal is to compare the algorithm's cost to the verification cost along the total order.

\EquiSortStatement{HamiltonianMeasure}

We interpret an $R$-competitive guarantee as a cost bound of $R\nu(\pi)$, including when $\nu(\pi)=0$. In that case, free preprocessing already determines the total order. As a reminder, here is our main result.

\maintheorem*

\noindent Thus the goal is to prove that the cost of \budgetSort (Algorithm~\ref{alg:kchromsort}) is $O(\nu(\pi) k\log n)$, in expectation and with probability at least $1-1/n$. Recall that \budgetSort first calls \equiSort to sort all color classes internally, and then performs a final merge. We analyze the merging step in Section~\ref{sec:analysis:mergeBB} where we prove the following theorem:

\begin{restatable}[MergeColors Cost]{theorem}{thmBBMerge}\label{thm:BBMerge}
   Algorithm~\ref{alg:mergeColors}, \mergeColors, is deterministic and performs comparisons of total cost $O(\nu(\pi) k\log n)$.
\end{restatable}

\noindent
Therefore, it remains to analyze the cost of \equiSort to sort all the color classes internally.
We first remind the reader about the parameters used by \equiSort (Algorithm~\ref{alg:equiSort}).

\begin{enumerate}
    \item In a normal iteration, \equiSort reduces the maximum bucket size~$M$ to at most $L=\lfloor M/E\rfloor$, where $E=6/5$ (Line~\ref{alg:equiSort:ratioSizes}).
    \item With $D_0=20$ and $m=17$, we set $L_0=\max\{D_0,m(\lfloor\log n\rfloor+1)\}$.
    \equiSort switches to the final pass as soon as $\lfloor M/E\rfloor\le L_0$ (Line~\ref{alg:equiSort:Dzero}).
    \item In a normal iteration, \textsc{SelectBySample} uses $\textsc{SampleSize}=\lfloor\sqrt{FM}\rfloor$ with $F=45$.
    In the final iteration, $\textsc{SampleSize}=M$.
    Thus, sampling $\min\{\textsc{SampleSize},|D|\}$ elements from each relevant bucket~$D$ gives us the entire bucket in the final iteration.
\end{enumerate}

\noindent Next, we divide the iterations of the outer while loop of \equiSort into \emph{normal} iterations and the \emph{final} iteration.

\EquiSortStatement{NormalIteration}

\begin{lemma}\label{lem:iterations}
The number of normal iterations is at most $\lceil\log_E n\rceil=O(\log n)$ deterministically.
\end{lemma}
\begin{proof}
    Each normal iteration reduces the maximum bucket size by a factor of at least~$E$.
    After $t$ normal iterations, the maximum bucket size is therefore at most~$n/E^t$.
\end{proof}

\EquiSortStatement{BigDescendants}

For the analysis, we attribute the cost of all attempts to split~$B$ and its big descendants during this iteration to~$B$ itself.
Its separation measure, critical cost, and useful sets remain fixed throughout this normal iteration.
At the start of the next normal iteration, we repeat this accounting with the then-current big buckets.

\vspace{3mm}\noindent\textbf{Separation Measure.} We will focus on bounding the cost of \equiSort during the normal iterations. Crucially, \emph{instead of relating the cost of \equiSort directly to the cost of the Hamiltonian $\nu(\pi)$,
we develop a lower bound on $\nu(\pi)$, called the separation measure $\mu(\pi)$}, and we will relate the cost of \equiSort to this measure instead.
Note that the total order $\pi$ induces for each color $\beta$, the restriction $\pi_\beta:\{1,\ldots,|V_\beta|\}\to V_\beta$.

\EquiSortStatement{SeparationMeasure}

\EquiSortStatement{SeparationLowerBound}

\begin{proof}
  Let $S$ be the set of all separation edges $(x,y)$ over all colors.
  Each element $x$ is the left endpoint of at most one such edge,
  hence the map sending $(x,y)\in S$ to the Hamiltonian edge
  $(x,\mathrm{succ}_\pi(x))$ is injective.
  For $(x,y)\in S$ of color $\beta$, the definition of $\mu_{\pi,\beta}$ gives
  \[
     \mu_{\pi,\beta}(x,y)
     =
     \min_{x\le z\le y} c\bigl(\beta,\mathrm{color}(z)\bigr)
     \le
     c\bigl(\beta,\mathrm{color}(\mathrm{succ}_\pi(x))\bigr)
     =
     c\bigl(x,\mathrm{succ}_\pi(x)\bigr).
  \]
  Summing over $(x,y)\in S$ and using injectivity gives the claim.
\end{proof}

\subsection{Overview of the proof}

Section~\ref{sec:highlevelanalysis} shows how the following three bounds for \equiSort and the merge bound of Theorem~\ref{thm:BBMerge} imply Theorem~\ref{thm:main}.
We first recall which costs we attribute to a big bucket in a normal iteration.

\EquiSortStatement{SplittingCost}

\EquiSortStatement{BigBucketCost}

\EquiSortStatement{NormalIterationsCost}

\EquiSortStatement{FinalIterationCost}

\subsection{Normal Iterations: Proofs of Theorems~\ref{thm:bigbucket} and~\ref{thm:allnormaliterations}}

The goal of a normal iteration is to reduce the size of any bucket to at most $L = \lfloor M/E \rfloor$. Consider any big bucket $B$ at the beginning of a normal iteration, i.e., the setting of Theorem~\ref{thm:bigbucket}. From now on, we will assume $B$ has color $\beta$ and usually suppress the subscript in $B_{\beta}$. In order to understand the expected total cost incurred in splitting $B$ to buckets of size at most $L$, we will first try to understand how much cost is incurred to achieve this with probability at least 1/2. The following cost will be critical to our analysis. Define the parameter~$P:=3/4$.

\EquiSortStatement{CriticalCost}

Throughout this normal iteration, we keep the original bucket~$B$ and its critical cost~$C_B$ fixed. Until all its descendants are small, we follow its unique big descendant~$B'\subseteq B$. The useful sets defined below, and their defining ranks, refer to the original~$B$.

\EquiSortStatement{CriticalColorRound}

We remark that \equiSort is oblivious to the critical cost, or the current critical color round. The reason for the term "critical" becomes clear in the next lemma.

\EquiSortStatement{CriticalRoundSuccess}

\noindent Assuming the correctness of Lemma~\ref{lem:critical-is-half} for now, we show how to prove Theorem~\ref{thm:bigbucket}.

\EquiSortStatement{CumulatedColorCost}

\begin{proof}
    For each color~$\alpha$, the sum of the terms $c(\beta,\alpha)$ in this sequence is at most the last queue value extracted for $(\beta,\alpha)$, which is at most $iC_B$. Summing over at most~$k$ colors proves the claim.
\end{proof}

Next, we define the constant $S := 1/(1-P-1/D_0) = 1/(1-3/4-1/20) = 5$.

\EquiSortStatement{SplittingBudget}
\begin{proof}
    The next lemma, Lemma~\ref{lem:PinCardinality} proves that there are at least $(1-P-1/D_0)|B|$ edges with cost at least~$C_B$ in~$B$.
    Hence, the separation measure of~$B$ is at least $\mu(B) \ge C_B (1-P-1/D_0)|B| = C_{B}|B|/S$.
\end{proof}

\EquiSortStatement{CriticalCostCardinality}

\begin{proof}
    By definition, there are at least $\lceil P(|B|-1)\rceil$ edges of cost at most~$C_B$.
    Calculate $\lceil P(|B|-1)\rceil \ge P(|B|-\frac{|B|}{|B|}) \ge P(|B|-\frac{|B|}{D_0})=|B|(P-P/D_0)\ge |B|(P-1/D_0)$.
    Conversely, there are at least $|B|-1 - \lceil P(|B|-1)\rceil +1$ edges of cost at least~$C_B$.
    Calculating $|B| - \lceil P(|B|-1)\rceil \ge |B| - P(|B|-1) -1 \ge |B| - P|B| +P -1\ge|B| - P|B| -1 =|B|(1-P-1/|B|) \ge |B|(1-P-1/D_0)$.
\end{proof}

\noindent\textbf{Proof of Theorem~\ref{thm:bigbucket}:} In a normal iteration, one call to \textsc{SplitBucket} on a big descendant of~$B$ performs $O(|B|)$ comparisons.
By Lemmas~\ref{lem:cumulatedColorCost} and~\ref{lem:splittingBudgetJustified}, if splitting finishes in critical color round~$I$, the total cost is $O(kIC_B|B|)=O(kI\mu(B))$.
Lemma~\ref{lem:critical-is-half} applies after every unsuccessful history, so $\Pr[I>i]\le 2^{-i}$ for all $i\ge0$. Hence $\mathrm{E}[I]=\sum_{i\ge0}\Pr[I>i]\le2$, and the expected cost is $O(k\mu(B))$.

\subsubsection{Supporting lemmas for the proof of Lemma~\ref{lem:critical-is-half}}

We first recall the concentration bound used to analyze \textsc{PivotSplit}.

\begin{lemma}[Hoeffding Bound~\cite{hoeffding1963probability}]\label{lem:Hoeffding}
    Let~$U$ be a set and $X\subset U$. Let $p=|X|/|U|$.
    Let $S$ be a uniform sample of fixed size from $U$ without replacement.
    Then, for $t\ge0$,
    \[
        P[|S\cap X| \ge |S| (p+t)] \le e^{-2 |S|  t^2}
    \]
    We will also use the bound
    \[
        P[|S\cap X|\ge |S|/2]\le ((1+3p)/2)^{|S|}.
    \]
\end{lemma}
The second bound follows by expanding $\mathrm{E}[4^{|S\cap X|}]\le(1+3p)^{|S|}$ and applying Markov's inequality. In the expansion, the probability that any specified $j$ sample positions all lie in~$X$ is at most~$p^j$.

\noindent Next, in order to talk about good splits, we introduce the concept of rank.

\EquiSortStatement{RelativeRank}

\EquiSortStatement{RelativeRankOrder}

\EquiSortStatement{GoodPivot}

\EquiSortStatement{PivotSplitSuccess}

\begin{proof}
    Suppose that the sample median has relative rank in $(r_E,1-r_E)$.
    If it is itself an $\alpha$-pivot, it is good for~$B$ and we are done.
    Otherwise the two exterior children have size at most~$L$, so only the middle child can be big.
    This child is prepared and lies entirely on one side of each $\alpha$-pivot in the list, since the two delimiting pivots are consecutive.
    If any pivot in the list is good for~$B$, the middle child therefore also has size at most~$L$.

    Thus failure requires the sample median to lie in one of the two rank tails. The lower tail has at most $|B|/6$ elements, and the upper tail at most $|B|/6+1$. Since $|B|\ge20$, their fractions are at most $1/6$ and $13/60$, respectively. In either case, at least half of the sample lies in that tail. The second bound in Lemma~\ref{lem:Hoeffding} and a union bound give
    \[
        P[\text{failure}]\le (3/4)^m+(33/40)^m
        \le (3/4)^{17}+(33/40)^{17}<1/18.
    \]
    Sampling the whole bucket gives its true median and cannot fail.
\end{proof}

Next, we consider the case that \textsc{SelectMono} is called in a critical color round.

\EquiSortStatement{SelectMonoSuccess}
\begin{proof}
    Consider a normal iteration, so $M\ge20$ and $|B|\ge M/E>12$. At most $r_E|B|+1$ elements at either end of~$B$ can fail to be good pivots. Thus there are at least $(1-2r_E)|B|-2\ge |B|/2$ good pivots, each leaving children of size at most $\lfloor |B|/E\rfloor\le L$.
    Let $h=\lfloor\sqrt{45M}\rfloor\ge30$. We sample $\min\{h,|B|\}$ elements uniformly without replacement from~$B$.
    If $|B|\le h$, the whole bucket is sampled and a good pivot is selected with certainty. Otherwise, sampling without replacement misses all good pivots with probability at most
    \[
       (1-1/2)^h\le 2^{-30}<1/18.
    \]
\end{proof}

\subsubsection{Good Pivot Appears}\label{sec:goodpivotappears}

In a normal iteration, every big bucket~$B$ satisfies $|B|>L>L_0\ge D_0=20$.

 In what follows, the color of $B$ is $\beta$. We start by counting good pivots inside $B$, and good ``separation edges'' inside $B$ (recall Definition~\ref{def:separationMeasure}); the latter will be used to find good pivots outside $B$.

\EquiSortStatement{RankIntervalCardinality}

\begin{proof}
    Write $N=|B|$. The element ranks are $j/N$ for $1\le j\le N$, and the edge ranks are $(j+1/2)/N$ for $1\le j<N$. Thus we count integers in $(aN,bN)$ and $(aN-1/2,bN-1/2)$, respectively. The assumptions on~$a,b$ ensure that all these integers have the required indices. Any open interval of length~$w$ contains at least $w-1$ integers, so both counts are at least $(b-a)N-1\ge(b-a-1/D_0)N$.
\end{proof}

Recall from Definition~\ref{def:re} that $r_E=1-1/E=1/6$.
We divide the good rank interval $[r_E,1-r_E]$ into three parts.
In the middle interval we look for a cheap separator~$p$ of a color~$\alpha\ne\beta$.
In the two outer intervals we look for elements $v,w\in B$ with $v<p<w$.
If all three are sampled, any representative of the $\alpha$-antichain containing~$p$ lies between $v$ and~$w$ and is therefore a good pivot.

\EquiSortStatement{UsefulFraction}

\EquiSortStatement{UsefulSets}
\EquiSortStatement{UsefulSetCardinality}
\begin{proof}
    We use Lemma~\ref{lem:relsizeToCardinality}.
    For $U^-_B$ and $U^+_B$, we have $b-a=r'_u$, giving the fraction $r'_u-1/D_0=r_u$.
    For $U^*_B$, consider the separation edges $(x,y)$ of~$B$ whose lower endpoint satisfies $r_B(x)\in(r_2,r_3)$. There are at least $(r_3-r_2-1/D_0)|B|$ such edges, since every element in this rank interval has a successor in~$B$. By Lemma~\ref{lem:PinCardinality}, at most $(1-P)|B|$ of these edges have separation cost greater than~$C_B$.
    Each remaining edge has a separator~$p$ of a cheap color strictly between~$x$ and~$y$, because $C_B<c(\beta,\beta)$. Then $r_B(p)=r_B(x)\in(r_2,r_3)$, so $p\in U^*_B$. Distinct edges give distinct separators. Hence
    \[
        |U^*_B|\ge \bigl(r_3-r_2-1/D_0-(1-P)\bigr)|B|
        =(r'_u-1/D_0)|B|=r_u|B|.
    \]
\end{proof}

\EquiSortStatement{UsefulSamplesSelectPivot}
\begin{proof}
    Let~$p$ be the sampled element in~$U^{(\alpha)}_B$, and let $v\in U^-_B$ and $w\in U^+_B$ be the other elements.
    By Observation~\ref{lem:relRankToCmp} and the definition of $U^{(\alpha)}_B$, $U^-_B$, and $U^+_B$, we know $v<p<w$.
    Every sampled $\alpha$-element in the same antichain as~$p$ also lies between $v$ and~$w$.
    This antichain lies strictly between the delimiting pivots, so \textsc{SelectBySample} selects one of its elements~$q$ as a new pivot.
    We have $v<q<w$ and hence $r_B(q)\in [r_E,1-r_E]$, so $q$ splits~$B$ well.
    Passing to the subset~$B'$ cannot increase the size of either side of this split.
\end{proof}

\EquiSortStatement{SampleMissProbability}

\begin{proof}
    If we sample all of~$D$, we miss~$X$ with probability zero for nonempty~$X$ and with probability one for $X=\emptyset$.
    Otherwise we draw $h$ elements without replacement, so
    \[
        \Pr[S\cap X=\emptyset]\le (1-|X|/|D|)^h
        \le \exp\!\left(-h\frac{|X|}{|D|}\right).
    \]
    Since $F=45$ and $M\ge D_0=20$, we have $h\ge30$.
    For $|X|\ge r_u|D|$ the bound is therefore at most $e^{-h r_u}\le e^{-30(4/45)}=e^{-8/3}<1/9$.
\end{proof}

Section~\ref{sec:everythingtogether:overview} combines these lemmas to complete the proof of Lemma~\ref{lem:critical-is-half}.

\subsubsection{Total cost of all normal iterations, with high probability}\label{sec:allnormaliterations}

Theorem~\ref{thm:bigbucket} bounds, in expectation, the cost of splitting a single big bucket within a single normal iteration.
For the high-probability bound in Theorem~\ref{thm:allnormaliterations}, we charge the cost of the normal iterations to the at most $n$ separation edges of~$\pi$.
For each edge we bound the total cost charged to it over all normal iterations.

\begin{proof}[Proof of Theorem~\ref{thm:allnormaliterations}]
    Fix a color $\beta$ and one of its separation edges $e$, with separation cost $c_e := \mu_{\pi,\beta}(e)$; recall $\sum_e c_e = \mu(\pi)$, summed over all separation edges of all colors.
    At the beginning of a normal iteration, either the endpoints of~$e$ already lie in different buckets, in which case it receives no charge, or they lie in a unique bucket~$B$ of color~$\beta$.
    In the latter case, we charge to~$e$ a share of the cost of splitting~$B$ as follows.
    If $B$ is not big, or $e$ is not one of the (at least $(1-P-1/D_0)|B|$, by Lemma~\ref{lem:PinCardinality}) edges of $B$ of cost at least $C_B$, we charge nothing to $e$ in this iteration.
    Otherwise, as in the proof of Theorem~\ref{thm:bigbucket}, if $B$ finishes splitting in critical color round $I$, the cost of splitting $B$ (and its big descendants) in this iteration is $O(kIC_B|B|)$.
    Because a constant fraction of the edges of $B$ have cost at least $C_B$ (Lemma~\ref{lem:PinCardinality}), charging $O(kIC_B) \le O(kIc_e)$ to each such edge accounts for the whole cost of splitting $B$ in this iteration.

    Set $I=0$ in iterations that do not charge~$e$. By Lemma~\ref{lem:critical-is-half}, conditional on the history at the start of any normal iteration, the waiting time~$I$ satisfies $\Pr[I>i]\le2^{-i}$ for all $i\ge0$, whichever bucket contains~$e$.

    For this fixed edge, we may therefore couple these waiting times with independent $\mathrm{Geometric}(1/2)$ variables $R_1,\ldots,R_t$, one per iteration, so that each waiting time is at most its corresponding~$R_r$. Here $t=O(\log n)$ is a deterministic upper bound on the number of normal iterations from Lemma~\ref{lem:iterations}; unused iterations receive no charge. To obtain the coupling, use a fresh uniform variable in each iteration and apply the inverse distribution functions of the conditional waiting time and of $\mathrm{Geometric}(1/2)$. The conditional tail bound gives the pointwise domination. The actual waiting times need not be independent.

    The total charge to~$e$ is thus at most $O(kc_e)\sum_{r=1}^t R_r$. Since $\mathrm{E}[(4/3)^{R_r}]=2$, Markov's inequality gives, for a suitable constant~$c_1$,
    \[
        \Pr\Bigl[\textstyle\sum_{r=1}^t R_r>c_1\log n\Bigr]
        \le 2^t(4/3)^{-c_1\log n}\le n^{-2}.
    \]
    Hence the total charge to~$e$ is $O(kc_e\log n)$ with probability at least $1-n^{-2}$. There are fewer than~$n$ separation edges in total, so a union bound shows that with probability at least $1-1/n$, every edge~$e$ is charged at most $O(kc_e\log n)$ over the whole run.

    Since the charges account for the entire cost of every normal iteration, the total cost of all normal iterations is then at most $\sum_e O(kc_e\log n) = O(k\log n)\sum_e c_e = O(k\mu(\pi)\log n)$, as claimed.
\end{proof}

\subsection{Final Iteration: Proof of Theorem~\ref{thm:overallFinal}}

At the start of the final iteration, the maximum bucket size~$M$ satisfies $\lfloor M/E\rfloor\le L_0$.
Hence $M<E(L_0+1)\le 2L_0=O(\log n)$.

\begin{observation}\label{obs:final2M}
    Consider a finalising call to \textsc{SplitBucket}($bb,~1,~B,\alpha$,~\textsc{SampleSize}$=M$).
    We have $|B|\le M$, and the call will perform at most $2|B|M + O(|B|\log n)$ comparisons.
    These comparisons can be charged to their endpoints in~$B$ so that each element receives at most $2M + O(\log n)$ charges.
\end{observation}
\begin{proof}
    Charge each pivot-classification comparison to the element being classified, each bichromatic sample comparison to its endpoint in~$B$, and each monochromatic sorting comparison to either endpoint.
    Fix~$x\in B$. The first exhaustive \textsc{PivotSplit} charges~$x$ for $O(\log n)$ comparisons. If its resulting child-bucket is nonsingleton, $x$ participates in one selection step and the final \textsc{PivotSplit}, which again charges~$x$ for $O(\log n)$ comparisons.
    If $\alpha\ne\beta$, \textsc{SelectBySample} compares~$x$ to at most $2M$ elements of color~$\alpha$, from at most two neighboring buckets.
    If $\alpha=\beta$, \textsc{SelectMono} sorts the entire child, whose size is at most~$M$. Using mergesort, no pair is compared twice, so~$x$ participates in at most $M-1$ comparisons in this step. Both cases satisfy the stated bound, and summing over~$x\in B$ bounds the total number of comparisons.
\end{proof}

\begin{lemma}\label{lem:noMoreCheapEdges}
    Fix any cost $C$. Assume all color pairs $(\alpha',\beta')$ with $c(\alpha',\beta')<C$ have been exhaustively processed: either by the free preprocessing, or by calling \textsc{SplitBucket} with \textsc{SampleSize}$=M$ on every nonsingleton bucket.
    Then each (separating) edge in any bucket~$B$ has separation cost at least~$C$.
\end{lemma}

\begin{proof}
    Suppose a separation edge~$e=(x,y)$ of color~$\beta$ and separation cost less than~$C$ remains in a bucket~$B$. By Definition~\ref{def:separationMeasure}, there is an element~$p$ of some color~$\alpha$ in the closed interval $[x,y]$ with $c(\beta,\alpha)<C$.
    Free preprocessing already separates~$x$ and~$y$ if $c(\beta,\alpha)=0$. Otherwise consider the earlier call \textsc{SplitBucket}($bb,~1,~B_0,~\alpha,~$SampleSize$=M$), where~$B_0$ was the bucket containing both endpoints when this cheaper color pair was processed. Such a bucket exists because buckets only split, and the call occurs because $|B_0|\ge2$.

    If the first \textsc{PivotSplit} separates~$x$ and~$y$, they cannot subsequently belong to~$B$.
    Otherwise they remain together in a prepared nonsingleton child~$B'$.
    If $\alpha=\beta$, \textsc{SelectMono} sorts and selects every element of~$B'$, since $|B'|\le M$. The final exhaustive \textsc{PivotSplit} separates all its elements, including~$x$ and~$y$. This also covers separation-cost witnesses at the endpoints of~$e$.

    Now let $\alpha\ne\beta$, so $x<p<y$. If~$p$ was already a pivot, the first exhaustive \textsc{PivotSplit} would have separated~$x$ and~$y$. Otherwise, since~$B'$ is delimited by consecutive $\alpha$-pivots, $p$ belongs to one of its at most two overlapping $\alpha$-buckets. All elements of these buckets and~$B'$ are sampled. In particular, the comparisons with~$x$ and~$y$ place the sampled $\alpha$-antichain containing~$p$ strictly between these endpoints. \textsc{SelectBySample} selects a representative~$p'$ of that antichain. The final exhaustive \textsc{PivotSplit} uses~$p'$ and separates~$x$ and~$y$, again a contradiction.
\end{proof}

The same argument justifies termination with the attempt limit described in Appendix~\ref{sec:runtime}.
By Lemma~\ref{lem:sep-measure-vs-nu} and the finite-Hamiltonian promise, every separation edge has finite cost.
Hence a bucket exhausted against every finite-cost color must be a singleton.

\noindent\textbf{Proof of Theorem~\ref{thm:overallFinal}.}
Define the cost of \emph{finalizing} the instance as the cost incurred over all calls to \textsc{SplitBucket}(...,\textsc{SampleSize}$=M$), i.e., in the finalizing loop of Equisort, Algorithm~\ref{alg:equiSort} with~$L=1$.
Note that in this situation, Equisort does not reinsert color pairs into the priority queue (in Line~\ref{alg:equiSort:enqueue}), so the loop is effectively a greedy pass over the situation.
We charge comparisons to elements as in Observation~\ref{obs:final2M}.
Once an element is in a singleton bucket, it receives no further charges.
Fix an element~$x$ of color~$\beta$ in a nonsingleton bucket at the start of the final iteration.
Among the separation edges of~$V_\beta$ incident to~$x$, choose an edge~$e$ of maximum separation cost~$C$.
As long as the bucket containing~$x$ is nonsingleton, it contains at least one separation edge incident to~$x$.
By Lemma~\ref{lem:noMoreCheapEdges}, the current comparison price is at most the cost of this edge and hence at most~$C$.

There is at most one call to \textsc{SplitBucket} on a bucket containing~$x$ for each of the $k$ colors.
By Observation~\ref{obs:final2M}, each such call charges~$x$ for at most $2M+O(\log n)$ comparisons.
Since $M=O(\log n)$, we can charge all $O(k\log n)$ comparisons for~$x$ to~$e$ at a total cost of $O(Ck\log n)$.
Each separation edge receives charges only from its two endpoints.
Summing over all separation edges gives a total cost of $O(\mu(\pi)k\log n)$ for the final iteration.

\subsection{Analysis of the  Merging Step}\label{sec:analysis:mergeBB}

In this section we analyze the merging step of \budgetSort and prove the following Theorem. Its analysis is closely related to the analysis of the $O(n)$ competitive sorting algorithm of Gupta and Kumar~\cite{gupta2001sorting}. Note that monochromatic comparisons are irrelevant because elements of the same color are already compared by assumption.

\thmBBMerge*

\begin{proof}

    The function \textsc{mergeColors} (Algorithm~\ref{alg:mergeColors}) proceeds in rounds, round~$i$ handling costs in $[c_i,2c_i)$, where $c_i=2^i$.
    Each selected comparison makes its pair comparable, and known relations are never lost, so every round terminates with all pairs in its cost band known or implied.
    By assumption, every Hamiltonian edge has finite cost. Its order is known within a color, established by free preprocessing, or known or implied by the end of its cost round.
    These edges determine the total order by transitivity, so \mergeColors terminates after finitely many rounds without any infinite-cost comparison.
    In the following, we charge the comparisons in round~$i$ to Hamiltonian edges of cost at least~$c_i$, charging each such edge at most $O(c_i k\log n)$.
    Summing geometrically over the rounds with $2^i\le C$, an edge of cost~$C$ then pays $O(Ck\log n)$ in total.

    Consider an exponential (binary) search that leads to identifying the successor~$s^{\alpha}_v$ of~$v$ among the current pivots of color~$\alpha$.
    Define the ``arrow'' $v \mapsto s^{\alpha}_v$ to represent the selected comparison and this search, together with their cost. $v$ is called the tail of the arrow and $s^{\alpha}_{v}$ the head of the arrow.
    Here $x=v$ in Line~\ref{alg:mergeColors:xy} and $\alpha$ is $y$'s color, so $v<s^{\alpha}_v\le y$.
    An arrow cannot recur, since its known relation would already imply the selected comparison.
    At the start of round~$i$, all edges of cost below~$c_i$ are known or implied.
    If every Hamiltonian edge between $v$ and $s^{\alpha}_v$ had cost below~$c_i$, their already established relations would imply $v<s^{\alpha}_v\le y$. Thus $x$ and $y$ would have been comparable before the selected comparison, contradicting their selection.
    Hence, let~$e$ be the smallest edge (the one closest to~$v$) of the Hamiltonian of cost~$\ge c_i$ between~$v$ and $s^{\alpha}_v$, and assign the arrow~$v \mapsto s^{\alpha}_v$ to~$e$.
    For any edge~$e$ of the Hamiltonian, let~$A_e$ be the set of arrows assigned to~$e$ in this round.
    Observe that $s^{\alpha}_v$, irrespective of the~$v$, is the smallest pivot of color~$\alpha$ above~$e$, so there can be at most~$k$ different heads of arrows in~$A_e$ (one for each color).
    By the argument of Gupta and Kumar~\cite{gupta2001sorting}, there cannot be two tails that point to the same head in~$A_e$, for the sake of completeness, we repeat this argument here:
    Assume there were two different such arrows, $a\mapsto x$ and $b \mapsto x$ with $a>b$.
    Every Hamiltonian edge between~$b$ and~$a$ has cost below~$c_i$, since otherwise the arrow $b\mapsto x$ would be assigned to an earlier edge than~$e$. Thus $b<a$ is known before this round.
    Let $(b,y)$ be the selected pair that led to $b\mapsto x$, so $a<x\le y$, and $y$ has the same color as~$x$. The pair $(a,y)$ has the same price as $(a,x)$ and hence belongs to the current cost band.
    If $a$ and $y$ are already comparable, their known order and $b<a$ imply $b<y$. Otherwise, $(b,y)\prec(a,y)$ contradicts the maximality of the selected pair. Both cases contradict the selection of $(b,y)$.
    Hence, $|A_e|\le k$. Each selected comparison and its search use $O(\log n)$ comparisons, all of cost below~$2c_i$, giving the claimed charge of $O(c_i k\log n)$ per edge and completing the proof.

\end{proof}

  \section{InversionSort~\cite{goswami2024algorithm} does not generalize}\label{sec:inversionsortfails} For two colors, the algorithm InversionSort by Goswami and Jacob~\cite{goswami2024algorithm} has a competitive ratio of $O(\log^3 n)$, so we need to generalize (to $k>2$) and improve upon InversionSort (for $k=2$, we are aiming for a tight $\Theta(\log n)$ bound). Unfortunately, the analysis of InversionSort seems to inherently hit a $\Omega(\log^2 n)$ barrier, so even for $k=2$ it is unlikely to give us a tight bound.

Even if we were to relax our goal to achieve a $O(k \log^{O(1)} n)$ competitive ratio, InversionSort does not seem to generalize for $k>2$. We present some reasons here, as these reasons steered us towards \budgetSort, which is substantially different from a generalization of Inversion Sort.

Suppose that no comparison between keys $x$ and $y$ results\footnote{Unlike the famous ``nuts and bolts'' setting, this ``no matches'' scenario seems to make the problem much harder. This is evidenced by the fact that while a simple textbook randomized algorithm exists for nuts and bolts, that algorithm fails in the absence of a matching nut-bolt pair. The algorithm Inversion Sort for the no-matches setting, and its analysis, are considerably more challenging.} in $x=y$, and that red-blue costs are much cheaper than the monochromatic costs. A random blue $b$ partitions $V_{red}$ into $R_{<b}$ and $R_{>b}$, and now a random red $r$ (say, $r \in R_{<b}$ partitions $V_{blue}$ into $B_{<r}$ and $B_{>r}$, where $b \in B_{>r}$. The main difficulty in the $k=2$ case overcome by InversionSort was the fact that unlike the nuts and bolts setting, \emph{subproblems overlap}: $R_{<b}$ needs to be sorted into both $B_{<r}$ and $B_{>r}$. In InversionSort, random comparisons are performed between elements of $R_{<b}$ and both opposing blue buckets $B_{<r}$ and $B_{>r}$. If an ``inversion'' (a pair $(r',b')$ consisting of a red element $r'$ from $R_{<b}$ and a blue element $b'$ from either $B_{<r}$ such that $r'<b'$, or $B_{>r}$ such that $r'>b'$) is found, $R_{<b}$ is pivoted using $b'$ and bucket containing $b'$ is split using $r'$.

InversionSort maintains a sorted partitions of the red elements and the blue elements in so-called buckets. That is, $V_{red}= \sqcup_{j} B^{red}_{j}$ where for all $j$, all elements in $B^{red}_{j}$ are smaller than all elements in $B^{red}_{j+1}$, and similarly for $V_{blue}$. More importantly, unlike Quick Sort, InversionSort proceeds in a BFS-style fashion, where one inversion-finding comparison is performed for all pairs of overlapping-buckets. Thus in the above example, InversionSort would also perform inversion-finding between $R_{>b}$ and $B_{>r}$. The intuition is that a pivot that splits $R_{<b}$ well may be in $B_{>r}$, which could be a large bucket, and instead of only trying to split $R_{<b}$ and $B_{>r}$ with each other, a good pivot for $B_{>r}$ may lie in $R_{>b}$, so that problem should be solved in parallel too, and this chain continues. InversionSort adapts itself to the instance by finding inversions faster in areas where the reds and blues are interleaved more, and afterwards it resorts to the necessary monochromatic comparisons.

Now imagine ${{k}\choose{2}}$ copies of the above scenario, one for every color-pair. A red bucket $B_{red}$ has two overlapping buckets for every non-red color, and these buckets could have very different sizes and very different comparison costs, and many of them overlap each other. In InversionSort, a successful inversion-finding step is followed by a pivoting step for the overlapping pair of buckets. However, this creates a problem: if we find a red-blue inversion, and we only use this to split the red and blue buckets, then it is no longer true that a green bucket, that previously had two opposing blue buckets, continues to do so. On the other hand, if we split the green bucket with the blue pivot found in the inversion, we pay a cost that is linear in the size of the green bucket, but this could be a problem: a) there is no guarantee on the quality of this pivot, as it came from a red-blue finding step, and b) the green bucket could be much larger than the red and blue buckets, and its (potentially useless) pivoting cost dominates the red-blue inversion finding and pivoting costs combined.

  \section{Obtaining the Runtime Bound in Remark 2}\label{sec:runtime}

To obtain the runtime bound, maintain lists of unfinished big buckets for each color pair and cache the pivot arrays used for binary search until new pivots are inserted.
In a normal iteration with maximum size~$M$, after $M$ attempts to split a bucket using one color, refine its remaining big descendant exhaustively against that color, as in the final pass.
The unique big descendant inherits the attempt counter; all descendants inherit the information that a color has been exhausted and need not be tried again.
The exhaustive step takes $O(M^2)$ comparisons and bucket operations, charged to the $O(M)$ comparison allowance for each preceding attempt in the cost analysis.
No skipped color can contain a useful separator, so the critical-round progress argument still applies.
There are $O(n/M)$ big buckets at the start of an iteration, each tried with at most $k$ colors, giving $O(knM)$ bucket work.
Since $M$ decreases geometrically, these bounds sum to $O(kn^2)$; initialization, pivot-array maintenance and the final pass fit within this bound.
For \mergeColors, skip empty price bands and maintain backward pointers in the two chains of each color pair.
There are $O(kn)$ pointer advances and selected comparisons; scanning the $O(k^2)$ candidate pairs per selection requires $O(k^3n)$ reachability queries.
Each selection inserts at most two edges; importing earlier comparisons requires only the earliest known successor per element and target color.
Thus $O(kn)$ edge insertions suffice, and incremental reachability on the sorted color chains~\cite[Theorem~2]{tunc2024cssts} gives $O(k^3n\log n)$ time for merging.

\fi
\end{document}